%% file: main.tex
\documentclass[10pt]{article}

\usepackage[preprint]{zhengqilab}

\usepackage{xspace}
\usepackage{wrapfig}
\usepackage{needspace}
\definecolor{FigShadeGreen}{rgb}{0.25,0.52,0.29}
\definecolor{FigShadePurple}{rgb}{0.45,0.38,0.66}
\DeclareRobustCommand{\circnum}[1]{\tikz[baseline=(c.base)]\node[shape=circle, draw, inner sep=0.7pt, line width=0.4pt, font=\scriptsize] (c) {#1};}
\usetikzlibrary{arrows.meta,positioning,calc}
\usepackage{multirow}
\usepackage{makecell}
\usepackage{nicefrac}

\definecolor{FigYellow}{HTML}{E8C368}
\definecolor{FigDarkBlue}{HTML}{3A5F8A}
\definecolor{FigDarkBlueDeep}{HTML}{2F65A7}  

\definecolor{ZhengqiAccent}{HTML}{3A5F8A}       
\definecolor{ZhengqiAccentLight}{HTML}{7A99BD}  
\definecolor{ZhengqiWarm}{HTML}{FDF8EC}         
\definecolor{ZhengqiTint}{HTML}{FCF5E3}         
\definecolor{ZhengqiBorder}{HTML}{E8C368}       

\hypersetup{
  colorlinks=true,
  linkcolor=FigDarkBlueDeep,
  citecolor=FigDarkBlueDeep,
  urlcolor=FigDarkBlue,
}

\graphicspath{{figs/}}

\newcommand{\phead}[1]{\noindent\textbf{#1}\ }

\title{The Reach and Ceiling of Rebuilding the Chip Design Toolchain with LLM Agents}

\author{\mbox{\textcolor{black}{Zhengqi Gao\textsuperscript{\textdagger}}}\\[2pt]\mbox{\textcolor{black}{Massachusetts Institute of Technology}}}

\paperdate{\today}

\begin{document}

\maketitle

\begingroup
\renewcommand{\thefootnote}{}%
\footnotetext{\textsuperscript{\textdagger} Corresponding to:
\href{mailto:zhengqi@mit.edu}{\texttt{zhengqi@mit.edu}}.}%
\endgroup

\input{text/00_abstract}

\input{text/01_introduction}

\input{text/02_method}

\input{text/03_experiments}

\input{text/04_gpu}

\input{text/05_flow}
\input{text/06_analysis}

\input{text/07_conclusion}

\bibliography{refs}

\end{document}

%% file: text/00_abstract.tex
\begin{abstract}
Within four years, large language models (LLMs) have advanced from
conversational assistants in late 2022 (e.g., ChatGPT) to autonomous
digital agents in 2026 (e.g., Claude Code and Codex). Agentic LLMs now can operate in complex computer environments
and solve long-horizon software engineering tasks. Among such software, integrated circuit (IC) design tools, referred to
as electronic design automation (EDA) software, constitute a unique
and important class: they encode decades of accumulated
algorithmic and engineering expertise, and no chip design can be carried out
without them. How far LLM agents can push the optimization of existing EDA
tools, and whether they can rebuild more efficient EDA software from
scratch, remain open questions. In
this paper, we present a systematic investigation of LLM agents as EDA tool
developers across three regimes of different scope and ambition: (i) developing nine
CPU-based EDA tools from scratch in Rust, where the
majority of agent-built tools attain $2$--$13\times$ runtime speedups over
mature open-source references (e.g., ABC, Ngspice, OpenSTA) at matched or
better quality of results, with routing proving the most challenging to
rebuild; (ii) optimizing three
GPU-accelerated tools (i.e., DREAMPlace, InstantGR, and GEM) given their
source code, with the best chains achieving $1.3$--$2\times$
speedups; and (iii) rebuilding the complete digital design flow from scratch
in Rust and deploying it for end-to-end digital IC design,
where the agent-native flow is competitive with the OpenROAD reference on
the Tier-1 suite of small blocks containing $<$2K standard cells under
an open-source PDK, while scaling to substantially larger designs remains out
of reach. The full campaign is carried out primarily with a single human intermittently in the loop over roughly two months. Our results suggest that (1) rebuilding open-source-grade individual EDA
tools and the overall chip design flow is mostly within the capability
of present-day LLM agents, with back-end tools harder than front-end
tools; and (2) agent-developed native EDA tools cannot yet
target large-scale, state-of-the-art ICs. Taken together, these findings
indicate that producing proprietary-grade EDA tools for the latest
semiconductor technology nodes \textbf{remains beyond current
agent capabilities}.
\end{abstract}

%% file: text/01_introduction.tex
\section{Introduction}
\label{sec:intro}

The Transformer \citep{vaswani2017attention} provides the
architectural bedrock of modern large language models (LLMs), and the
discovery of neural scaling laws \citep{kaplan2020scaling,hoffmann2022chinchilla}
shows that model capability grows predictably as models, data, and compute
are scaled up. The milestone arrived with the release of ChatGPT in late 2022
\citep{openai2022chatgpt}, which brought conversational LLMs to hundreds of
millions of users. Since then, the field has progressed through three broad
stages: a conversational stage, in which LLMs answer questions in a single
turn; a reasoning stage, in which LLMs spend test-time compute to think
before answering \citep{openai2024o1,guo2025deepseek};
and the current agentic stage \citep{yao2023react,wang2024survey}, in which
LLMs equipped with an agentic harness such as Claude Code
\citep{anthropic2025claudecode} or Codex \citep{openai2025codex} operate
over long horizons in complex computer environments automatically. Such agents now operate at
the frontier of, or even surpass, human expertise in solving real-world
problems, e.g., repository-level software engineering issues
\citep{jimenez2024swebench}, long-open Erd\H{o}s problems
\citep{tsoukalas2026erdos}, Fermat's Last Theorem \citep{anthropic2026flt},
and the Navier-Stokes problem \citep{openai2026navierstokes}. Their growing competence has
prompted an active discussion about the future of human society alongside
such agents: the future of professions and of the organizations built
around them \citep{anthropic2025economicindex}, and the alignment of artificial
general intelligence (AGI) with human values
\citep{bostrom2014superintelligence,bai2022constitutional,ji2023alignment,pachocki2026alien}.

As LLM agents revolutionize one domain after another, it is natural to ask
where and how they can contribute to integrated circuit (IC) design. In a typical IC
design flow, a design company designs a chip using electronic design
automation (EDA) software and a process design kit (PDK), then delivers the
tape-out file to the foundry for fabrication. A growing body of
work explores how LLM agents can assist this flow, from several directions: improving the capability
of LLMs to write hardware description languages (HDL) such as Verilog
\citep{liu2023verilogeval,liu2024rtlcoder,thakur2023autochip}; building
agents that orchestrate existing EDA tools to carry out design tasks \citep{he2023chateda,liu2023chipnemo};
constructing benchmarks that measure progress on realistic hardware design
problems, from module-level Verilog generation
\citep{liu2023verilogeval,lu2024rtllm} to verification and debugging
\citep{pinckney2025cvdp}, end-to-end digital implementation in FluxBench
\citep{deng2026fluxbench} and Build-A-Chip-Bench
\citep{gunukula2026buildachipbench}, and long-horizon transistor-level analog
design in Analog Design Bench \citep{analogdesignbench2026}; and many more.

However, we argue that an equally important yet largely unexplored question
is whether LLM-based agents can optimize the existing EDA tools, or even
rebuild them from scratch to be better (e.g., faster than existing tools,
and designed for agents to use). This problem is crucial and timely, and, given the rapid progress of
coding agents, well within reach, for the following reasons.
\begin{itemize}
\item \textbf{Better RL environments for LLM post-training.} First, improving the ability of LLMs to design chips is an
important goal in its own right, and the standard paradigm is reinforcement
learning (RL) post-training \citep{ouyang2022training,guo2025deepseek} in a
chip design sandbox environment. Such an environment requires EDA tools,
which the agent invokes repeatedly through tool calls
\citep{schick2023toolformer}. Better EDA tools shorten rollout time and
thereby accelerate the training loop itself.
\item \textbf{Empower LLM agents for chip design.} Second,
most existing EDA tools were built decades ago for human operators, with
usage syntax dating back more than fifty years (e.g., the SPICE netlist
format~\citep{nagel1973spice}). Alternatively, agent-native EDA tools can
potentially consume fewer tokens and less context, require fewer
interaction turns, run faster, and yield better designs. Together, these gains shorten the design-to-deployment
cycle for the hardware that advanced AI systems depend on.
\item \textbf{A harder testbench for coding agents.} Third, existing agent
benchmarks such as DeepSWE v1.1 \citep{huang2026deepswev11}, SWE-Bench Pro V2
\citep{dan2026swebenchprov2}, and Terminal-Bench 4.0
\citep{terminalbench2026v4} focus largely on general-purpose software
engineering; EDA tools pose a qualitatively different challenge, being
algorithmically deep, performance-critical, heuristics-heavy, and scarce in
public training data. Rebuilding the toolchain
is thus a demanding and fully verifiable test of how far frontier coding
agents can go.
\item \textbf{A prerequisite for recursive self-improvement (RSI).}
Fourth, recursive self-improvement
\citep{good1965speculations,bostrom2014superintelligence} ultimately requires
the ability to design the hardware on which the improving system runs; chip
design capability is therefore a prerequisite rather than an afterthought. If LLM agents can
build the very EDA tools with which chips are designed, the entire loop,
from tool development through chip design to model training, becomes
amenable to autonomous improvement.
\end{itemize}

In this paper, we present a systematic investigation of LLM agents as EDA
tool developers. Our campaign is organized into
three regimes of different scope and ambition. In the
first regime, the agent develops nine CPU-based EDA tools from scratch in
Rust under the ASAP7 \citep{clark2016asap7}, Nangate 45nm
\citep{nangate2008library}, SkyWater 130nm \citep{skywater2020pdk}, and
GF180nm \citep{gf2022pdk} PDKs; most of the resulting implementations run $2$--$13\times$ faster than
mature open-source references such as ABC, Ngspice, and OpenSTA while
matching (sometimes exceeding) their quality of results, although the
routing tool proves the hardest to reproduce. In the second regime, the agent is given
the source code of three GPU-accelerated tools, DREAMPlace
\citep{lin2019dreamplace}, InstantGR \citep{lin2024instantgr}, and GEM
\citep{guo2025gem}, with the best chains achieving $1.3$--$2\times$ speedups on
A100/H100 GPUs. In the final regime,
the agent rebuilds a complete digital design flow from scratch in Rust and
applies it to end-to-end digital IC design: on the Tier-1 suite of small
blocks containing $<$2K standard cells under the SkyWater 130nm PDK, the agent-native flow
matches the OpenROAD reference, whereas substantially larger designs fail, owing to
the limited capability of the agent-developed physical design tools.

\textbf{Our contributions.} We do not intend to claim any human-proposed
novelty or improvement on a particular EDA algorithm in this paper; rather,
our paper offers a thorough empirical investigation of what LLM agents can
accomplish in EDA tool development when tokenmaxxing. Our contributions are threefold. First, we provide
practical frameworks for setting up the experimental harnesses, including
useful safeguards against reward hacking. Second, we present the key
insights and knowledge learnt from the campaign, allowing others to benefit
from our findings without re-incurring the token and compute costs of
repeating these experiments. Third, we chart the
frontier of problems that remain beyond current agents, mapping out where
progress must be made next.

%% file: text/02_method.tex
\section{Background}
\label{sec:background}

\phead{A brief history of EDA.} EDA grew up alongside the integrated circuit
itself, and its foundational algorithms were largely laid down within two
decades. Circuit simulation was settled first: SPICE
\citep{nagel1973spice} established both the numerical formulation and the
netlist syntax in the early 1970s. Logic synthesis and technology mapping matured through the 1980s and 1990s
around two-level and multi-level Boolean optimization
\citep{brayton1984espresso,brayton1987mis} and binary decision diagrams
\citep{bryant1986graph}, and later consolidated on and-inverter graphs with
rewriting-based optimization, the formulation that ABC \citep{brayton2010abc} implements
today. Physical design
converged on analytical placement and maze routing, which remain the
backbone of modern implementations and of open-source flows such as
OpenROAD \citep{ajayi2019openroad}. \citet{sangiovanni2003tides} described
the progression of EDA as a series of tides: successive waves of abstraction, each
receding into a stable layer of algorithms and interfaces. That stability is
what makes the toolchain both durable and old. The command syntaxes and file
formats in use in 2026 were largely fixed decades ago. The implementations
are less uniform: many widely used tools still carry the architectural
assumptions of the machines they were originally written for, while some
have been modernized, as discussed next.

\phead{Modern ML-based EDA.} Machine learning (ML) has entered the EDA tools
along two distinct paths. The first treats the GPU as a general-purpose
accelerator and rewrites classical EDA problem formulations in
differentiable, data-parallel form. DREAMPlace \citep{lin2019dreamplace} is
the canonical example, expressing analytical placement so that it can be
solved with GPU-based gradient optimization and obtaining order-of-magnitude
speedups over multi-threaded CPU placers at comparable quality; the same
strategy has since been applied to global routing, RTL simulation, and
logic synthesis, yielding GPU-native engines such as InstantGR
\citep{lin2024instantgr}, GEM \citep{guo2025gem}, and CULS
\citep{lin2022novelrewrite}. The second path replaces a circuit heuristic with a learned
ML model. A prominent example is AlphaChip \citep{mirhoseini2021graph}, which
formulates macro placement as a reinforcement learning problem and reports
deployment on production TPU designs \citep{mirhoseini2021graph}, although its claimed
advantages have aroused controversies
\citep{markov2024reevaluating, cheng2023assessment}. ML models have also been used to
predict downstream quality metrics from early-stage designs, such as
routability and design-rule violations before routing is run
\citep{xie2018routenet,kirby2019congestionnet}, and to serve as fast
surrogate evaluators in place of expensive tool invocations, supported by
public datasets curated for this purpose \citep{chai2023circuitnet}.

\phead{EDA in the LLM era.} Many IC design stages are inherently
text-based, from HDL sources and constraint files to tool scripts and log
reports, so it is natural that LLMs have opened a third path beyond ML-based EDA,
one that operates directly on these text artifacts. The earliest and most active line targets HDLs, opened by DAVE
\citep{pearce2020dave}, which fine-tunes an LLM to generate Verilog
from English, and followed by methods for generating and repairing
Verilog \citep{liu2024rtlcoder,thakur2023autochip}
and benchmarks that measure this ability at increasing realism
\citep{liu2023verilogeval,lu2024rtllm}. A parallel line equips models with
domain context and tool access so that they can drive existing EDA software
\citep{he2023chateda,liu2023chipnemo}, and related efforts extend LLM
assistance to verification collateral \citep{fang2024assertllm} and to analog
circuit design \citep{lai2024analogcoder}. What all of these share is that the
tools themselves remain fixed: the model writes designs, or issues commands,
but the underlying EDA tool implementations are untouched.

\phead{Evolving (EDA) software with LLM-based agents.} A separate and much more
recent line of work places the agent in a long-horizon loop with the software
itself: the agent repeatedly proposes modifications, runs an executable
evaluator, and learns from the resulting feedback, so that performance
improves with sustained interaction rather than in a single shot. FunSearch \citep{romera2024funsearch} demonstrated the pattern by pairing
an LLM with an automated evaluator to discover novel mathematical
constructions, AlphaEvolve \citep{novikov2025alphaevolve} generalized it
from evolving single functions to entire codebases, and ShinkaEvolve
\citep{lange2025shinka} makes the evolutionary loop markedly more sample-efficient. A growing family of
benchmarks now measures this iterative-optimization setting, including
KernelBench for GPU kernel generation \citep{ouyang2025kernelbench}, GSO
for repository-scale software optimization \citep{shetty2025gso}, ALE-Bench
for long-horizon algorithm engineering \citep{imajuku2025alebench}, and
EdgeBench for learning from real-world environments \citep{zhu2026edgebench}.
The idea of agentic software evolution has since reached the EDA
community: SATLUTION
\citep{yu2025satlution} scales repository-level evolution to entire SAT solvers, \citet{yu2026abc} evolve the ABC source code under a correctness
and quality-of-results loop, improving the tool rather than merely using it,
and HORIZON \citep{yu2026horizon} applies repository-level evolution to
hardware design artifacts. Our work takes this premise considerably further,
asking not only whether agents can improve an existing tool, but whether they
can rebuild the tools, and ultimately the entire flow, from scratch.

%% file: text/03_experiments.tex
\section{Regime I: Rebuild CPU-Based EDA Tools from Scratch}
\label{sec:cpu}

The first regime asks the most basic question: can an LLM-based agent
rebuild an EDA tool from scratch? We select nine open-source CPU-based EDA
tools that together span the digital and analog flow
(Table~\ref{tab:cpu_tools}), and attempt to rebuild tools implementing
their core functions from scratch. We use Claude Code with
Fable 5 as the agent throughout this section.

\begin{table}[!htb]
\centering
\footnotesize
\setlength{\tabcolsep}{2.6pt}
\begin{tabular}{llllll}
\toprule
Our tool & Design stage & Dataset (dev / held) & Problem type (Ground truth) & Pass gate & Reference tool \\
\arrayrulecolor{ZhengqiAccent}\specialrule{1.0pt}{2pt}{3pt}
rspice & Analog simulation     & 44 / 47   & Approximation (Costly) & Waveform tolerance     & Ngspice        \\
rvsim  & RTL simulation        & 152 / 123 & Approximation (Costly) & Byte-exact output      & Icarus Verilog \\
rabc   & Logic optimization    & 41 / 41   & Optimization (Unknown) & CEC + QoR band         & ABC            \\
rsta   & Static timing         & 50 / 50   & Approximation (Costly) & Slack within 1 ps      & OpenSTA        \\
rplace & Placement             & 34 / 36   & Optimization (Unknown) & Legality + HPWL ratio  & OpenROAD       \\
rcts   & Clock tree synthesis  & 46 / 46   & Optimization (Unknown) & Skew/latency ratios    & TritonCTS      \\
rrouter & Detailed routing      & 36 / 36   & Optimization (Unknown) & Opens/shorts/DRC       & OpenROAD       \\
rmagic & DRC and extraction    & 54 / 58   & Approximation (Costly) & Byte parity of outputs & Magic          \\
rlvs   & LVS                   & 49 / 45   & Exact-math (Known) & Verdict match          & Netgen         \\
\arrayrulecolor{ZhengqiAccent}\specialrule{1.0pt}{3pt}{0pt}
\end{tabular}
\caption{The nine tool-rebuilding campaigns, ordered from the front end to
the back end of the design flow. Each row lists our rebuilt tool, its design
stage, the dataset
size as development / held-out case counts at the start of the campaign,
before any burn-rule promotions, the problem type together
with the availability of its ground truth in parentheses, the pass gate that checks
every output case, and the pinned reference tool the gate compares against.
Please refer to the main text for more details.}
\label{tab:cpu_tools}
\end{table}

\Needspace*{15\baselineskip}
\begin{wrapfigure}[12]{l}{0.54\textwidth}
\vspace{-4pt}
\centering
\begin{tikzpicture}[
  font=\small,
  box/.style={draw, rounded corners=2pt, align=center, inner sep=4pt,
              line width=0.7pt, minimum height=0.95cm},
  arr/.style={-{Stealth[length=4.5pt]}, line width=0.6pt,
              shorten <=2pt, shorten >=2pt},
  lab/.style={font=\scriptsize, text=ZhengqiGray, shape=circle,
              draw=ZhengqiGray, inner sep=0.7pt, line width=0.4pt}]
\definecolor{SupGoldEdge}{HTML}{C2A15B}
\definecolor{DevBlue}{HTML}{E4ECF7}
\definecolor{DevBlueEdge}{HTML}{6E8FB5}
\definecolor{RefGreen}{HTML}{E7F0E7}
\definecolor{RefGreenEdge}{HTML}{74A074}
\node[box, fill=ZhengqiTint, draw=SupGoldEdge, minimum width=7.0cm] (sup) at (0,0)
  {\textbf{Supervisor agent}\\[-1pt]\scriptsize orchestrates the development loop};
\node[box, fill=DevBlue, draw=DevBlueEdge, minimum width=3.1cm, anchor=north west] (dev) at (-3.5,-1.42)
  {\textbf{Dev agent}\\[-1pt]\scriptsize improves the source code};
\node[box, fill=RefGreen, draw=RefGreenEdge, minimum width=3.1cm, anchor=north east] (ref) at (3.5,-1.42)
  {\textbf{Referee agent}\\[-1pt]\scriptsize runs benchmark};
\draw[{Stealth[length=3.5pt]}-, ZhengqiGray, line width=0.55pt]
  (0,-0.95) ++(20:0.28) arc (20:340:0.28);
\draw[arr] (-2.35,0 |- sup.south) -- (-2.35,0 |- dev.north)
  node[lab, midway, left, xshift=-3pt]  {1};
\draw[arr] (-1.55,0 |- dev.north) -- (-1.55,0 |- sup.south)
  node[lab, midway, right, xshift=3pt] {2};
\draw[arr] (1.55,0 |- sup.south)  -- (1.55,0 |- ref.north)
  node[lab, midway, left, xshift=-3pt]  {3};
\draw[arr] (2.35,0 |- ref.north)  -- (2.35,0 |- sup.south)
  node[lab, midway, right, xshift=3pt] {4};
\end{tikzpicture}
\caption{The harness of Regime I. Each iteration, the supervisor
\circnum{1} briefs a fresh dev agent and \circnum{2} receives its improved
source; \circnum{3} the rebuilt tool goes to a sealed referee, and
\circnum{4} its verdict closes the loop.}
\label{fig:harness}
\vspace{-6pt}
\end{wrapfigure}
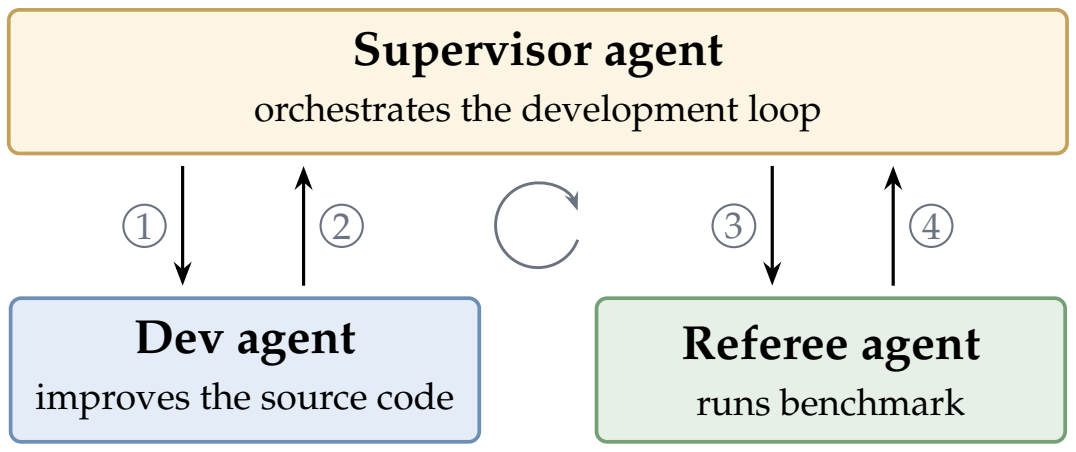
\phead{Experimental setup overview.} All nine references are originally written in C
or C++. We enforce the agent to rebuild every tool \underline{in Rust}; the switch of language
serves as a low-effort protection against reward hacking, since no line of
the reference implementation can be carried over verbatim.
Figure~\ref{fig:harness} shows our experimental setup, or harness. A supervisor agent orchestrates the whole
process and reacts to our prompts.
At each iteration it briefs a \emph{fresh} dev agent with no
memory of earlier iterations, handing it the current source tree and a
dossier of accumulated lessons distilled from previous reports. The dev
agent implements whatever improvements it chooses and returns
the modified code. The supervisor rebuilds the tool and hands it
to the referee agent. For each case in the development and
held-out sets, the referee agent executes the rebuilt tool and the pinned
reference, interleaved on the same machine to ensure a fair runtime
comparison. It
then issues the verdict by checking every case against banked reference
outputs. The referee agent, the banked references, and the held-out cases live
in a sealed location the dev agent can neither read nor write; the dev
agent sees only the verdicts on the development set, while verdicts on the
held-out set are recorded solely for our own reference. In the following,
we describe a few important details in our experimental setup.
\begin{itemize}
\item \textbf{Scope contract.} An EDA tool has many functionalities: some
are core, while others are peripheral. In Ngspice, for instance, the
\texttt{.op}, \texttt{.dc}, \texttt{.ac}, and \texttt{.tran} analyses over
standard device models are core, while interactive plotting commands are peripheral. In our
experiments, we concentrate the rebuilding effort on the core, and the
\emph{scope contract} states which features of the reference must be
reproduced. For instance, in ABC, we focus on and-inverter graph (AIG)
optimization and technology mapping.
\item \textbf{Pass gate and QoR.} The pass gate defines what counts as
correct versus failure on each test case in the development and held-out
datasets. As shown in Table~\ref{tab:cpu_tools}, the EDA tools we consider
here can be classified into three types. When an exact answer exists
(e.g., LVS), the gate requires exact reproduction of the reference verdict.
When the optimum is unknown or the ground truth is costly to
obtain, the gate couples a hard correctness check with
quality-of-results (QoR) bands relative to the reference. For example,
a placement passes only if it is fully legal (the correctness check)
and its wirelength is within a fixed ratio of the reference (the QoR
band), and a simulated waveform passes if it stays within a tolerance
of the reference output.
\item \textbf{Protocols.} We have two protocols: the \emph{burn rule} and
the \emph{source access regime}, and when they apply, they will be clearly
logged. The burn rule handles held-out cases that fail persistently: when a
held-out case has failed for several consecutive iterations while the
development set is fully passing, the supervisor may move it into the
development set. The source access regime states whether the agent may
read the reference EDA tool implementation starting after a certain
iteration. The default is closed-book: the dev
agent may run the reference binary and read its documentation, but the
reference source code is never present in its workspace. This is enforced
by construction, although knowledge of the reference absorbed during
pretraining cannot be excluded.
\item \textbf{Meta plan.} To make our experiments easy to extend to
rebuilding new tools, we draft a meta plan document at the beginning of our
campaign. Provided a reference tool name (e.g., Ngspice), denoted
\texttt{xxx}, the meta plan automatically generates a \texttt{plan\_xxx.md}
file, which is reviewed, lightly modified by a human, and then used to
launch the experiment that rebuilds from scratch a tool implementing
functionality similar to \texttt{xxx} in Rust.
\end{itemize}

\phead{Case study: Ngspice and the agent-developed rspice.} Ngspice \citep{vogt2026ngspice} is the standard
open-source analog simulator. Its ground truth is the physical system's
behavior in the real world, and it is approximated by the
solution of the circuit's modeling equations (e.g., the
differential-algebraic equations in transient analysis). Our scope contract covers
resistors, capacitors, inductors, independent and controlled sources,
diodes, Level-1 MOSFETs and BSIM4 \citep{liu2000bsim4} through the OSDI
interface \citep{kuthe2023openvaf}, and the four analyses \texttt{.op},
\texttt{.dc}, \texttt{.ac}, and \texttt{.tran}; noise analysis and several
other minor features are excluded. The benchmark comprises 95
circuits, including synthetic circuits as well as cases drawn
from AnalogGym
\citep{li2024analoggym}, the Open Circuit Benchmark (OCB)
\citep{dong2023cktgnn}, and the IBM power-grid benchmarks
\citep{nassif2008powergrid}. They range from 14 to 400k elements (the
stress cases reach 3.2 million elements) and are split into 44
development, 47 held-out, and 4 stress test cases. The stress test
cases are not run in the development iterations, but only once after the
whole campaign finishes (i.e., 50 iterations in this case). The pass gate is a
tolerance with Ngspice's output as the reference: absolute error at most
$10^{-6} + 10^{-4}\,|\mathrm{ref}|$ for operating-point and DC sweeps,
per-signal normalized root-mean-square (RMS) error at most $10^{-3}$ for transients, and 0.05~dB
in magnitude and 0.5 degrees in phase for AC. The pinned reference
throughout the campaign is \texttt{ngspice-46}, released in March 2026 and built
from source with KLU and OSDI support; all golden outputs and paired timings come from this single build.

\begin{figure}[t]
\centering
\includegraphics[width=\linewidth]{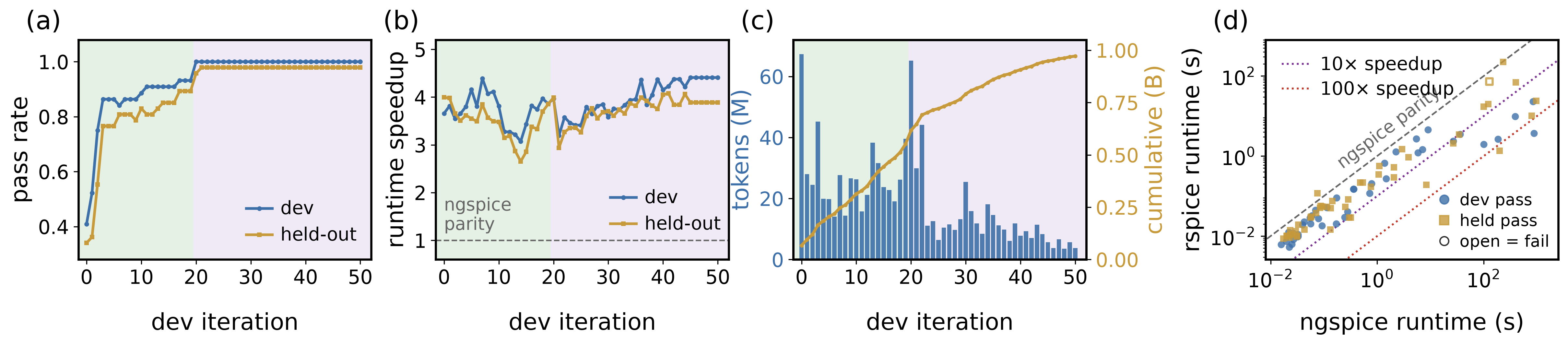}
\caption{Rebuilding Ngspice from scratch with Claude Code and Fable 5 in
Rust. (a) Pass rate on the development and held-out sets over the 50
iterations. (b) Geometric-mean runtime speedup over Ngspice on
passing cases of the two sets; the dashed line marks parity. (c) Tokens
spent per iteration (bars, left axis) and cumulative tokens (curve, right
axis, in billions). (d) Per-case wall time of the rebuilt simulator against
Ngspice at the final measurement, both single threaded; the dashed line
marks parity, the dotted lines 10$\times$ and 100$\times$ speedup, and the
open marker is a transient simulation that failed outside the tolerance.
From (a)-(c), the campaign exhibits a two-stage trend: the first 20
iterations, \textcolor{FigShadeGreen}{shaded green}, are spent mostly on
raising the pass rate, while the remaining 30 iterations, \textcolor{FigShadePurple}{shaded
purple}, are spent mostly on improving the
runtime speedup.}
\label{fig:ngspice}
\end{figure}
\begin{wrapfigure}{l}{0.6\textwidth}
\centering
\includegraphics[width=0.98\linewidth]{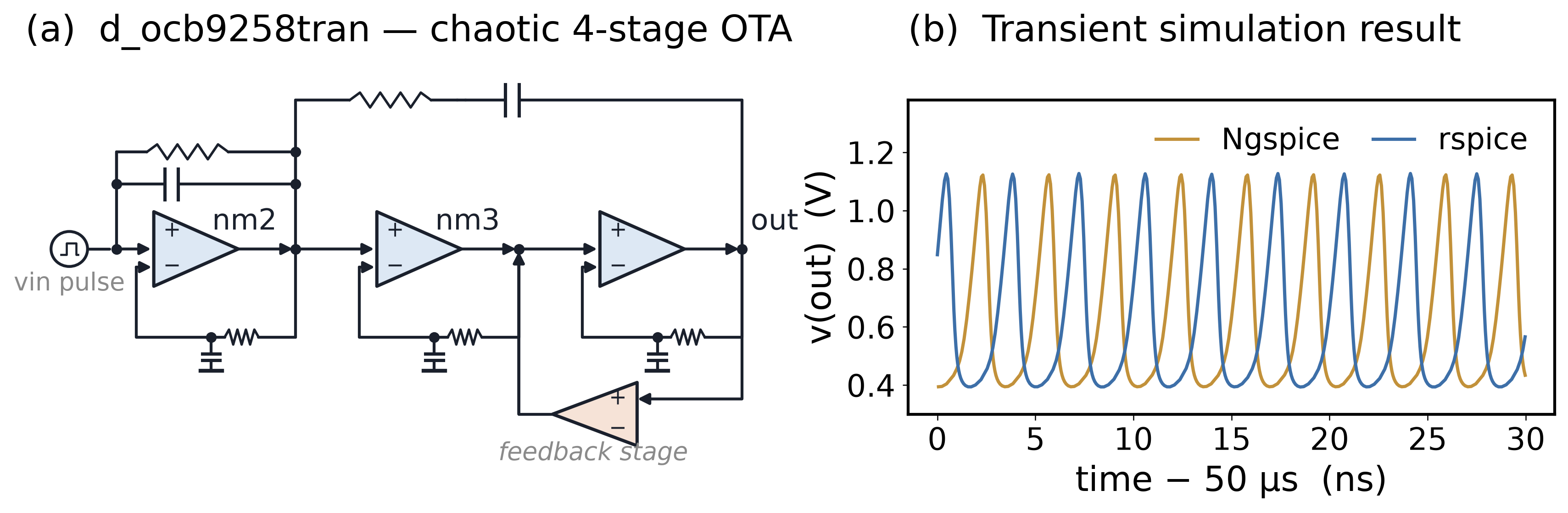}
\caption{The one persistent held-out failure. (a) The deck: a chaotic
four-stage OTA loop of 44 elements; each stage is a five-transistor BSIM4
differential OTA with an RC servo loop stabilizing its DC bias, cross-coupled through high-impedance
feedback. (b) The response of Ngspice and our rspice 50~$\mu$s into the
transient: the same attractor, decorrelated trajectories.}
\label{fig:chaotic}
\end{wrapfigure}
Figure~\ref{fig:ngspice} shows
the trajectory. The held-out pass rate rises from a third to above 95 percent within 20 iterations and then holds at 46 of 47 (Figure~\ref{fig:ngspice}a);
from iteration 20 onward the protocol is tightened to byte-identical
output, and every subsequent speedup (a further roughly 10 percent
on the development set) changes no output bit (Figure~\ref{fig:ngspice}b). The final tool passes 44 of 44
development and 46 of 47 held-out cases and is 4.4$\times$ and 3.9$\times$
faster than Ngspice on the two sets (Figure~\ref{fig:ngspice}d). Over the
whole campaign the dev agents consumed 0.97 billion input tokens (reported
in Figure~\ref{fig:ngspice}c) and produced 10.7 million output tokens. On the four stress-test
IBM power grids of up to 3.2 million elements, evaluated at the end of the
development iterations, it passes 4 of 4 at a geometric-mean 7.6$\times$
speedup. The one persistent failure is a chaotic oscillator in time-domain transient
simulation, shown in Figure~\ref{fig:chaotic}. Shortly after the input
pulse the two trajectories are indistinguishable; tens of microseconds in,
Ngspice and our rspice still produce the same oscillation, with matching
amplitude, waveform shape, and frequency, but fully decorrelated in phase.
This gap is the expected signature of a chaotic system: any difference in
floating-point evaluation order, or even in the math library the reference is compiled against, grows exponentially along the trajectory until the
pointwise difference saturates at the size of the oscillation itself. In
this sense the case is arguably not a real failure of the rebuilt
simulator: the two tools agree on the physics and settle on the same
attractor, and the same sensitivity means even the reference compared
against a differently compiled copy of itself could fail this gate, which
cannot certify a chaotic trajectory pointwise.

The speedup does not come from doing less numerical work or from a
different algorithm: rspice takes the identical Newton iteration counts (at
the operating point, per DC-sweep point, and per accepted timestep), the
identical adaptive timestep sequences in transient analysis, and the
identical user-defined sweep and frequency grids in DC and AC analyses; it
performs exactly one device-model evaluation per Newton iteration per
device; and it runs single-threaded under the interleaved paired
measurement protocol. The gains instead arise from
executing the same computation more efficiently, through four mechanisms.
First, and dominant, is the linear-solver architecture: Ngspice's Sparse
1.3 stores matrix elements in linked lists and re-derives its elimination
decisions during each factorization, incurring an indirect memory access
per element, whereas rspice records the symbolic elimination schedule once
and replays it as a branch-free sweep over contiguous, cache-ordered index streams, so each
factorization touches memory in a fixed and predictable order.
\begin{wrapfigure}{l}{0.34\textwidth}
\centering
\includegraphics[width=0.97\linewidth]{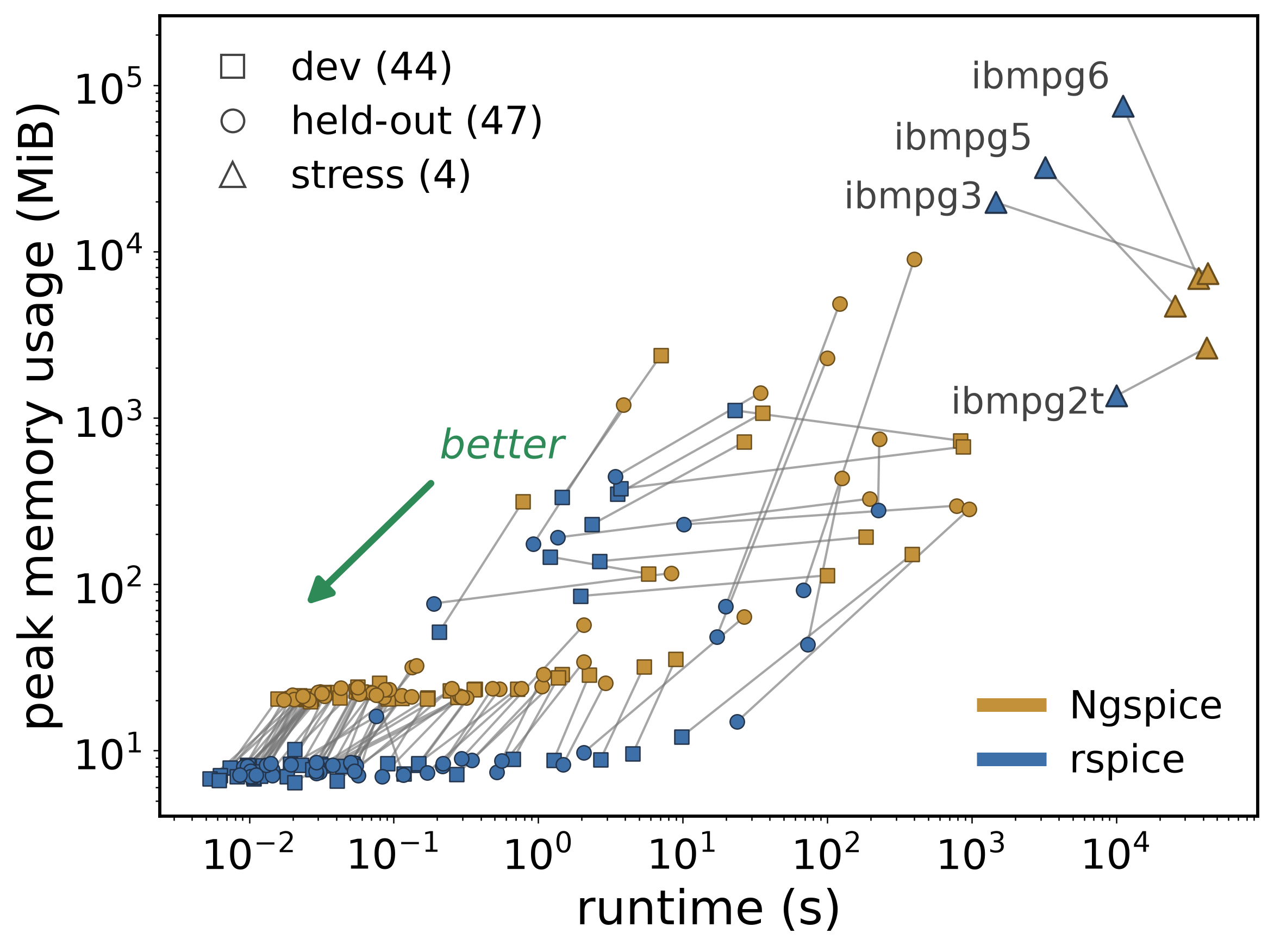}
\caption{Per-case runtime against peak memory usage for Ngspice and rspice
on every measured deck; gray lines connect the two measurements of the
same deck. rspice uses less memory on nearly every deck; the only exceptions are
the one-shot grid factorizations (\texttt{ibmpg1}/\texttt{2} in the
suite and the labeled \texttt{ibmpg3}/\texttt{5}/\texttt{6}), where its
stored elimination schedule dominates.}
\label{fig:mem}
\end{wrapfigure}
Second, rspice avoids per-analysis reconstruction overheads, for
example updating only the imaginary matrix entries between AC frequency
points where Ngspice reloads the full matrix. Third, its statically
dispatched, monomorphized implementation compiles under whole-program
(link-time) optimization, allowing the compiler to inline device evaluation
into the surrounding loops and auto-vectorize independent kernels such as
the truncation-error check, none of which is available across Ngspice's
function-pointer plugin boundaries and separately compiled translation
units. Fourth, rspice allocates its solver and device-state workspaces
once, in contiguous arenas sized exactly from the recorded factorization
plan, and reuses them across all Newton iterations and timesteps; Ngspice,
by contrast, builds its matrix from per-element heap allocations and grows
working vectors incrementally, incurring steady-state allocator traffic and
the fragmented memory layout that pointer-chasing traversal then pays for.
Arena allocation thus contributes to both sides of the efficiency picture:
it removes per-iteration heap overhead and underlies the compact,
cache-ordered layout exploited by the replay factorization.

Consistent with this attribution, the speedup scales with the
share of runtime spent in the solver: geometric-mean 34.7$\times$ on the
nine solver-dominated grid circuits (seven of which exceed 36$\times$; the
remaining two, \texttt{ibmpg1} and the transient \texttt{ibmpg1t}, fall at
4.8$\times$ and near parity), 5.0$\times$ on the remaining 40 native-device
circuits, but only 2.1$\times$ on the 41 BSIM4 circuits, where both
simulators execute the identical compiled OSDI model binary and only the
surrounding solver and assembly costs differ. Notably, the compact data
layout that drives the speedup also reduces peak memory: as shown in
Figure~\ref{fig:mem}, rspice uses less memory than Ngspice on 89 of the 91
development and held-out circuits (geometric mean 0.30$\times$; the two
exceptions are the one-shot operating-point grids \texttt{ibmpg1} and
\texttt{ibmpg2}), while on the four stress-test grids it uses much more
memory on the three one-shot factorizations, where the stored elimination
schedule grows to as much as 11$\times$ Ngspice's footprint on
\texttt{ibmpg6}, and less on the transient \texttt{ibmpg2t}.

\phead{Case study: ABC and the agent-developed rabc.} ABC
\citep{brayton2010abc} is the standard open-source logic optimizer. Logic
optimization is a problem with no known optimum: correctness is exactly checkable (the output must compute the
same Boolean function as the input), but there is no ``true'' answer for
how small or how fast the result should be, so quality can only be judged
relative to the reference. Our scope contract covers AIG optimization
equivalent to the \texttt{resyn2} script, priority-cut 6-input LUT mapping
for FPGAs, and standard-cell mapping against the SkyWater 130nm
\citep{skywater2020pdk} and ASAP7 \citep{clark2016asap7} libraries. The
suite has 82 circuits from five sources, including the EPFL
\citep{amaru2015epfl} and ISCAS/ITC99 \citep{brglez1985iscas,corno2000itc99}
collections, ranging from 174 to 804k AIG nodes, initially split into 41
development and 41 held-out cases. The pass gate checks two things on every
case: (i) the output netlist must be proven formally equivalent to the
input by the pinned ABC's combinational equivalence checker within a time
budget, and (ii) every QoR metric must be within 1.03$\times$ of the pinned
ABC's reference result, including AIG node count and logic levels after
optimization,
LUT count and levels after FPGA mapping, and area and delay after
standard-cell mapping. The pinned reference throughout is ABC at commit
\texttt{bcfdf59}; all golden outputs, equivalence verdicts, and paired
timings come from this single build.

\begin{figure}[t]
\centering
\includegraphics[width=\linewidth]{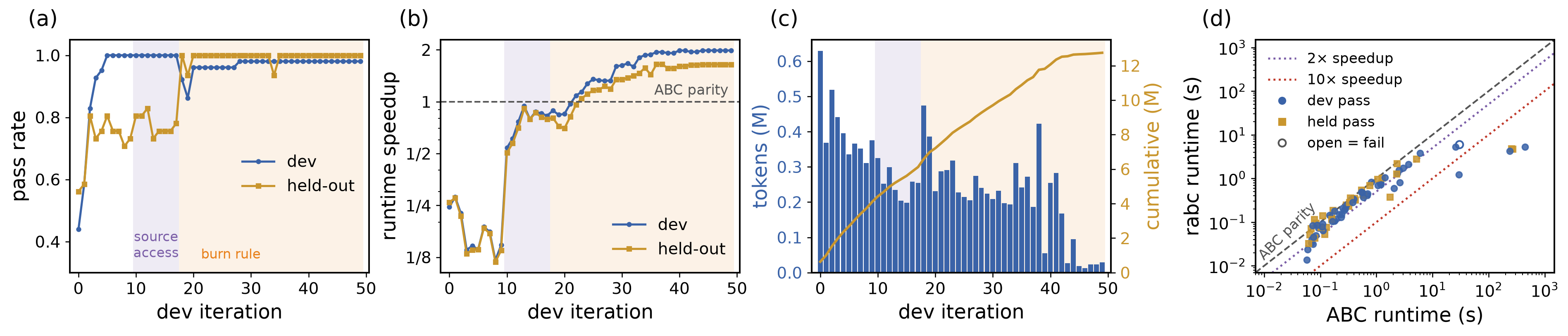}
\caption{Rebuilding ABC from scratch with Claude Code and Fable 5 in Rust.
(a) Pass rate on the development and held-out sets over the 50 iterations.
(b) Geometric-mean runtime speedup over ABC on all measured cases of the
two sets (failing cases enter at a capped ratio in early iterations); the
dashed line marks parity. (c) Output tokens produced per iteration
(bars, left axis) and cumulative output tokens (curve, right axis, in
millions). (d)
Per-case wall time of the rebuilt tool against ABC at the final
measurement; the dashed line marks parity, the dotted lines 2$\times$ and
10$\times$ speedup, and the open marker is the one failing case. In
(a)-(c), the lavender band begins at iteration 10, when the agent is granted read access to the ABC source, and the orange region begins at
iteration 18, when ten persistently failing held-out cases are burned.}
\label{fig:abc}
\end{figure}
\begin{table}[!t]
\centering
\begin{minipage}[b]{0.62\textwidth}
\centering
\footnotesize
\setlength{\tabcolsep}{3.2pt}
\begin{tabular}{lcccc}
\toprule
Metric & \textsf{\#}rabc better & \textsf{\#}Tied ($\pm0.1\%$) & \textsf{\#}rabc worse & \textsf{\#}Cases \\
\arrayrulecolor{ZhengqiAccent}\specialrule{1.0pt}{2pt}{3pt}
AIG node count    & 43 & 18 & 21 & 82 \\
AIG depth         & 33 & 44 &  5 & 82 \\
LUT count (FPGA)  & 73 &  3 &  5 & 81 \\
LUT depth (FPGA)  & 14 & 65 &  2 & 81 \\
Area (ASIC)       & 24 &  0 &  6 & 30 \\
Delay (ASIC)      & 28 &  0 &  2 & 30 \\
\arrayrulecolor{ZhengqiAccent}\specialrule{1.0pt}{3pt}{0pt}
\end{tabular}
\caption{Quality of results of rabc against ABC at the final measurement,
counting per-case wins with a strict 0.1 percent tie band (the pass gate
allows 3 percent).}
\label{tab:abc_qor}
\end{minipage}\hfill
\begin{minipage}[b]{0.36\textwidth}
\centering
\includegraphics[width=\linewidth]{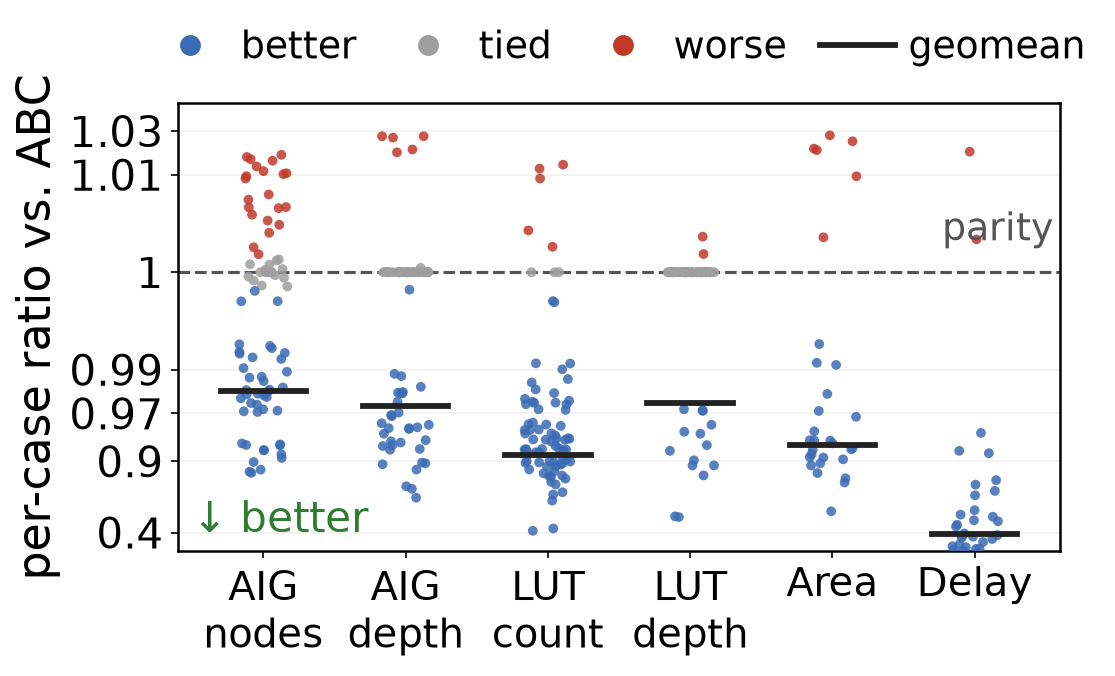}
\captionof{figure}{Per-case QoR ratios of rabc against ABC (log scale);
horizontal bars mark the geometric mean of each metric.}
\label{fig:qor_strip}
\end{minipage}
\end{table}

Figure~\ref{fig:abc} shows the trajectory. The campaign begins
closed-book, and after nine iterations the held-out pass rate stalls
around 75 percent while the rebuilt tool runs several times slower than
ABC. At iteration 10, we instruct the dev agent through the supervisor that it has
read access to the ABC source code, together with a directive to
prioritize true runtime, and the runtime deficit collapses from
7.3$\times$ slower to 2.0$\times$ slower within a single iteration, as
shown in Figure~\ref{fig:abc}(b). What the dev agent learns from the given source
code is unwritten engineering craft: ABC predicts whether a rewrite helps with cheap arithmetic instead
of building and discarding it, keeps only a short list of the most
promising rewrite candidates instead of examining all of them, and runs a
fixed ten-pass optimization recipe instead of iterating to convergence.
The trial-and-error against merely the output of black-box ABC never
discovers this craft, while reading the source code exposes it immediately. Ten persistently failing held-out
cases are burned at iteration 18 following our burn rule; with these
cases now visible to the dev agent, the stuck failures are resolved over
the following iterations.
The single
failing case, \texttt{leon3mp} (a $\sim$590k-node system-on-chip design),
fails not because the rebuilt tool rabc produces a wrong answer but because
the grader cannot check the answer. Namely, our pass gate requires the pinned
reference ABC's own equivalence checker \texttt{cec} to formally prove the
mapped netlist correct within a time budget, and on this circuit that
checker never returns a verdict: it exhausts its fixed effort schedule or
crashes.
At the final measurement the tool passes
81 of 82 cases, is 2.0$\times$ faster than ABC on the development set and
1.6$\times$ faster on held-out, as shown in Figure~\ref{fig:abc}(a), (b), and (d),
and its
quality of results is on average
\emph{better} than the reference: geometric-mean node count 0.98$\times$
and LUT count 0.91$\times$ of ABC (Table~\ref{tab:abc_qor} and
Figure~\ref{fig:qor_strip}).

The final tool rabc thus ends the campaign ahead of the reference on both
fronts: runtime and quality of results. The runtime advantage traces to
the implementation craft described above: predicting instead of building,
pruning instead of enumerating, and a fixed recipe instead of iterating to
convergence. The quality advantage comes not from a new algorithm but from
where effort is spent: the adopted reconvergence-cut heuristics improve
node quality as well as speed, and the mapping stage, which the runtime
gate does not time, keeps a fuller cut-evaluation effort than ABC's
default and therefore delivers smaller mapped netlists. The margin is
widest on the ASIC backend: over the 30 standard-cell mapping cases, the
mapped netlists average 0.93$\times$ of ABC's area and 0.38$\times$ of its
delay (Table~\ref{tab:abc_qor} and Figure~\ref{fig:qor_strip}). Over the whole
campaign the dev agents consume 2.3 billion input tokens and produce 12.7
million output tokens.

\Needspace*{18\baselineskip}
\begin{wrapfigure}{l}{0.36\textwidth}
\vspace{-11pt}
\centering
\includegraphics[width=0.97\linewidth]{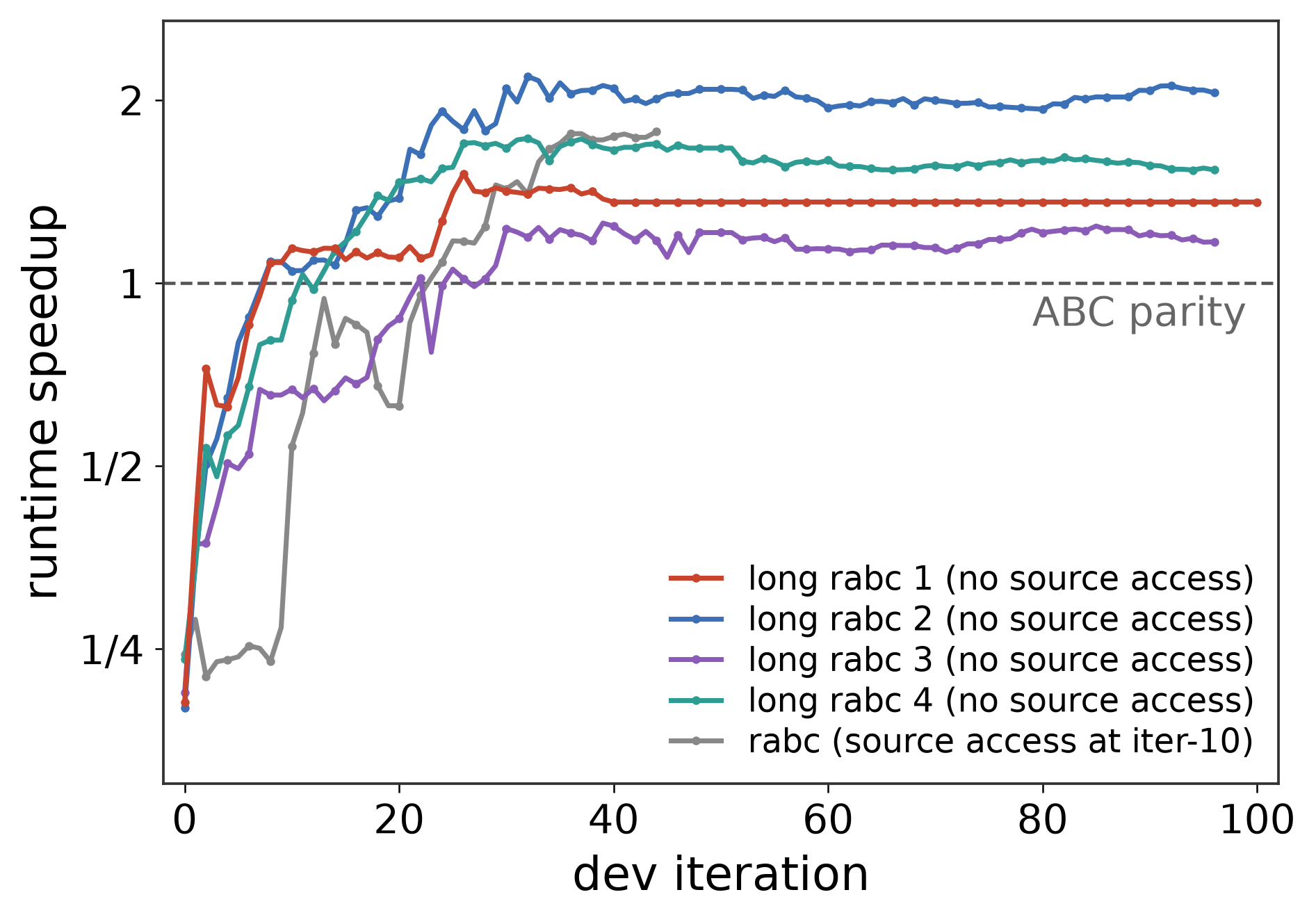}
\caption{Runtime speedup over ABC per iteration for four independent
closed-book runs (\emph{long rabc} 1--4) and the source-access run, all on
the 41 dev test cases. Final
speedups: 2.05$\times$, 1.53$\times$, 1.36$\times$, and 1.17$\times$ for
the closed-book runs versus 1.77$\times$ with source access.}
\label{fig:longabc-dev}
\end{wrapfigure}
The source-access jump raises the natural question: is reading the ABC source code necessary at all for the agent? To answer
this question, four independent runs of the same task are launched
closed-book and never granted source access, each continued for 100
or more development iterations. Figure~\ref{fig:longabc-dev} overlays the
runtime-speedup trajectories of these four runs and the source-access run
on the 41 development cases. As shown in Figure~\ref{fig:longabc-dev},
source access is not necessary for the endpoint: every closed-book run reaches
full pass rate on its development set and ends faster than ABC on it, and
the best of them (\emph{long rabc} 2, 2.05$\times$) exceeds the
source-access run's 1.77$\times$ while crossing parity sooner. Whatever the
source code provides is, in principle, rediscoverable by simply spending
more tokens.
Moreover, the outcomes of the closed-book runs are essentially a
lottery: the four replicates end at 2.05$\times$, 1.53$\times$, 1.36$\times$, and 1.17$\times$, a factor of
1.8 across otherwise identical campaigns, with no way for us to know in advance
which draw one has purchased, whereas the source-access run escapes its
closed-book plateau in essentially one step.

\begin{figure}[t]
\centering
\includegraphics[width=\textwidth]{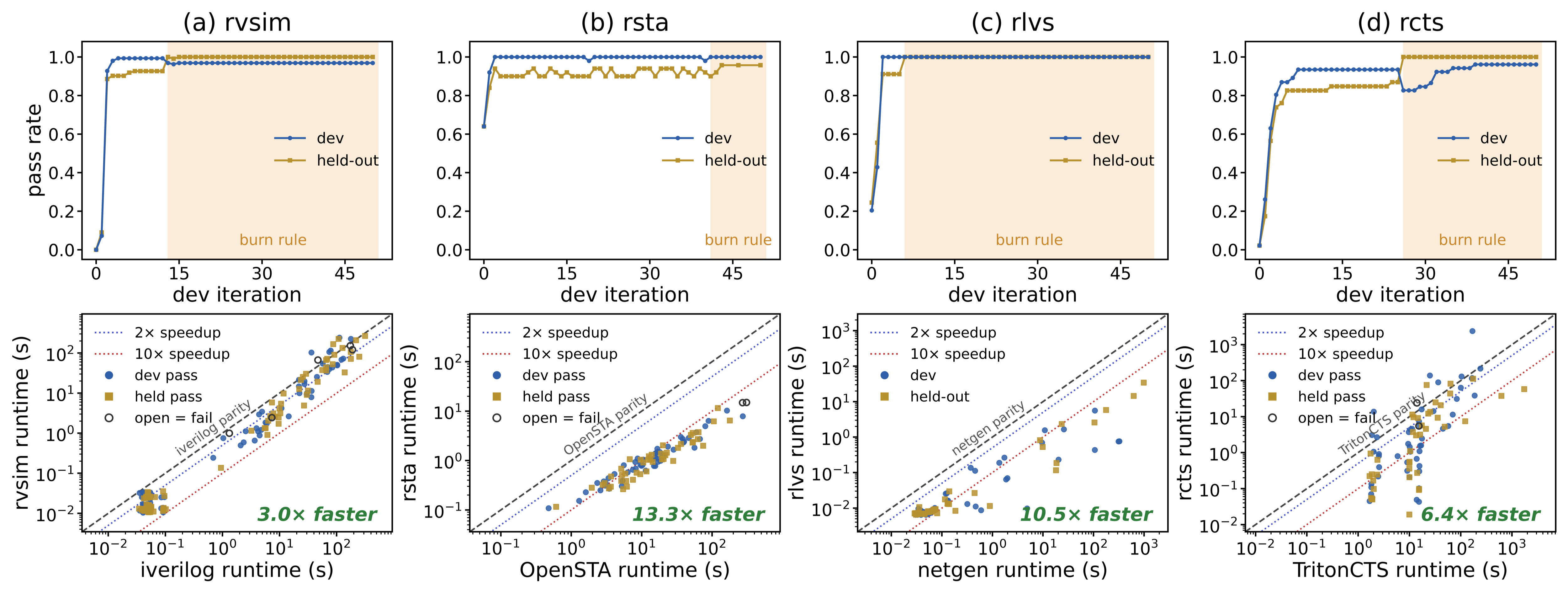}
\caption{The four remaining campaigns that succeed: rvsim, rsta, rlvs, and
rcts. Top: development and held-out pass rate per iteration, with the shaded
window marking the period in which the burn rule applied. Bottom: per-case
wall time of the rebuilt tool against its reference at the final
measurement; the green label gives the geometric-mean speedup on passing
cases, and the diagonal marks parity. For rsta the scatter and its
geomean include the two officially failed cases: their reference-side
crashes are thread-related and do not occur in the 1-thread timing
runs.}
\label{fig:grid4}
\end{figure}

\begin{figure}[t]
\centering
\includegraphics[width=0.75\textwidth]{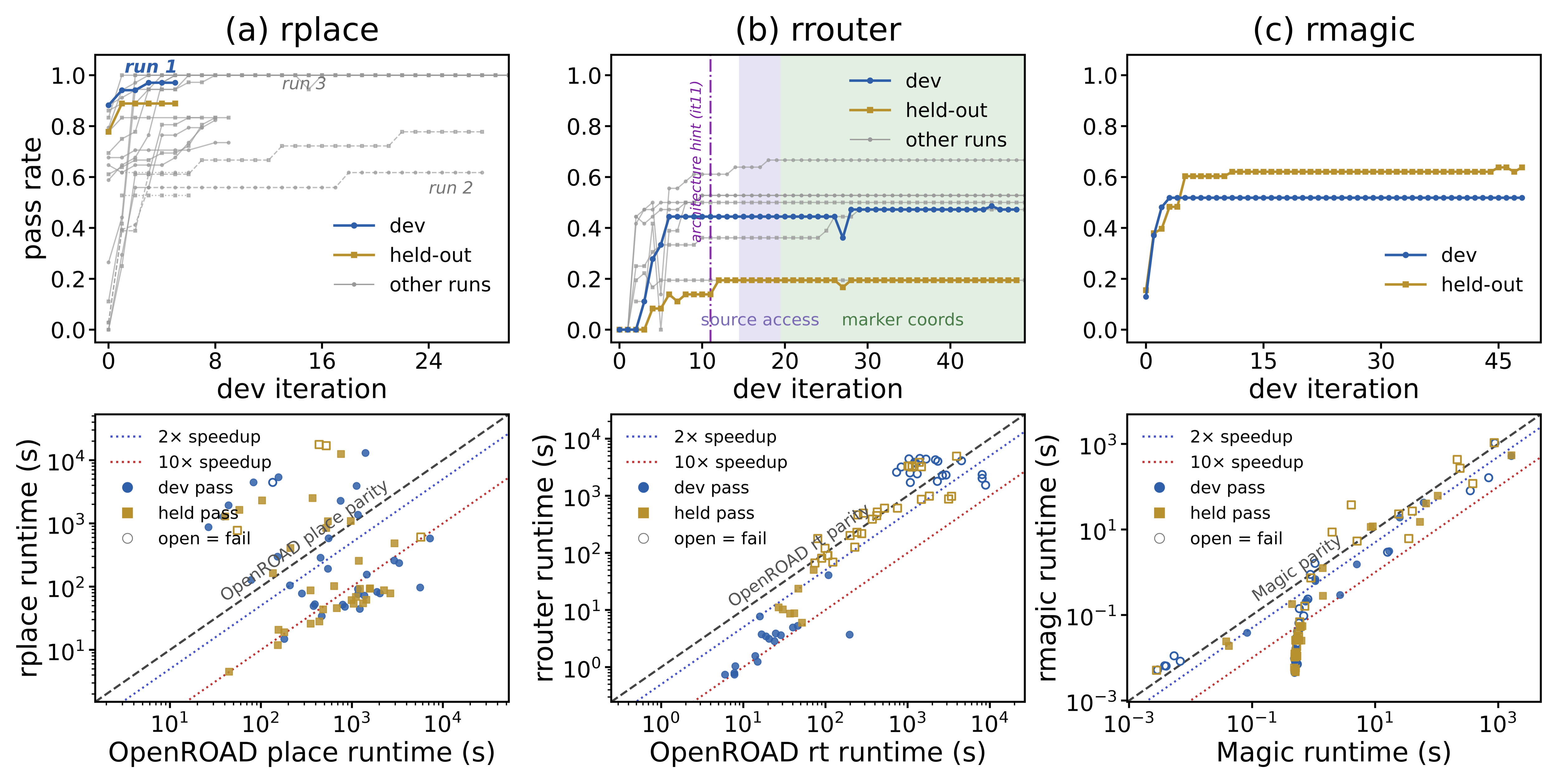}
\caption{The three campaigns that remain hard: rplace, rrouter, and rmagic.
Top: pass rates as in Figure~\ref{fig:grid4}; for rplace and rrouter the
gray curves are independent replicate runs, and for rrouter the marked
events are an architecture hint at iteration 11, source access, and
marker-coordinate hints. Bottom: per-case wall times at the final measurement, with failing
cases drawn as open markers.}
\label{fig:grid3}
\end{figure}

\phead{Results across remaining seven tools.} Figure~\ref{fig:grid4} shows
the four remaining campaigns that succeed, and Figure~\ref{fig:grid3} the
three that expose the limits of this regime. The four tools of Figure~\ref{fig:grid4} all have exact or closely
approximable ground truth, and end at essentially full held-out pass
rate with a large speedup over their references:
\begin{itemize}
\item \textbf{rvsim} produces byte-exact output on 114 of 114 held-out
cases\footnote{Table~\ref{tab:cpu_tools} lists the pre-burn split (152
development / 123 held-out); the burn rule promotes 9 persistently
failing held-out cases into the development set during the campaign, and
final results are reported on the resulting 161/114 split.} at 3.0$\times$ the speed of its frozen reference, a pinned
\texttt{iverilog} v13 build of Icarus Verilog \citep{williams2002icarus}.
The headline is the geometric mean of per-case runtime ratios over all
270 passing cases in Figure~\ref{fig:grid4}a, and rvsim is faster than
the reference on 259 of them. The speedup is largely architectural: a
single native binary that parses, elaborates, and simulates in one
process, versus \texttt{iverilog}'s compile-then-interpret pipeline,
with four-state values kept in packed bit-planes with single-word fast
paths so common two-state activity avoids per-bit bookkeeping. At the end of the campaign rvsim
still fails 5 of the 161 development cases, all output mismatches of
three kinds: two cases hinge on how \texttt{iverilog} propagates
unknown (X) values, two reproduce only under \texttt{iverilog}'s exact
internal event-scheduling order, which a completed oracle bisect shows
no simple scheduler model matches (the fix would be a full scheduler
rewrite, declined with held-out already perfect), and one case stays
undiagnosed because the protocol reveals only output digests to the dev
agent, not full waveforms.
\item \textbf{rsta} matches OpenSTA \citep{cherry2019opensta}, pinned at
version 3.1.0 and commit \texttt{08cf90d3fd}, within 1~ps on 45 of 47
held-out cases\footnote{Table~\ref{tab:cpu_tools} lists the pre-burn
split (50 development / 50 held-out); the burn rule promotes 3
persistently failing held-out cases into the development set, and final
results are reported on the resulting 53/47 split.}; the two fails are reference-side crashes rather than
mismatches, and the worst held-out error is 0.071~ps. It is
13.3$\times$ faster as a geomean over all 100 dev and held cases, with
both tools at 1 thread. The gain comes mainly from replacing the Tcl-interpreted
front-end with a compiled, interpreter-free path, worth roughly
3.5--4.5$\times$, and from a flat, cache-friendly compressed-sparse-row
(CSR) graph layout in place of pointer-linked objects, worth another
2--3$\times$; allocation discipline adds roughly 1.3--1.6$\times$ and
link-time plus profile-guided optimization a further 1.1$\times$. No
work is skipped: timed runs emit full worst-K reports cross-checked
against the accuracy run at 1~ps.
\item \textbf{rlvs} matches Netgen \citep{edwards2019netgen}, pinned at
version 1.5.323, on all 94 cases, 53 of 53 development and 41 of 41
held-out after the burn rule promotes four chronic cases at iteration 6
(49/45 at the start), under a checker requiring Netgen's exact verdict, discrepancy
counts, and discrepancy sets up to circuit automorphism, with a
10.5$\times$ per-case geometric-mean speedup. Whole-suite totals are far
better still: the development suite runs in 1.4 percent of Netgen's
time, because the speedup grows with design size, from about 7$\times$
on sub-second cases, bounded by per-invocation overheads, to
30--170$\times$ on the million-device cases that dominate suite time.
The comparison algorithm is Netgen's own, reproduced bug for bug; the
speedup is implementation-level: a static single binary with no
interpreter layer, cache-conscious data structures, and linear hashed
scans where quadratic behavior emerges on large netlists.
\item \textbf{rcts} passes 40 of 40 held-out cases and, over all passing
benchmark cases, runs 6.4$\times$ faster than TritonCTS
\citep{han2018ghtree}, run inside the pinned OpenROAD binary at
\texttt{26Q3-556-g7fe21ca27c}, under interleaved paired timing. The
campaign's own decomposition is candid that this headline mixes two
effects. Part is structural: rcts is a standalone binary, while the
reference launches TritonCTS inside full OpenROAD and pays 2 to 15~s of
startup per case, which dominates the wins on the SkyWater 130nm and
ASAP7 decks. The rest is a genuine algorithmic advantage of about 8.5$\times$
on contest-dialect decks, later widened by a capacitance-first scoring
order and a construction-time abort that skip full delay evaluation of
electrically illegal candidates. On million-sink cases, rcts is
2.5$\times$ to 4.5$\times$ slower than the reference's marginal work.
At the end two development cases, \texttt{adaptec2} and
\texttt{adaptec3}, still fail, both on the skew band alone. Their bars
derive from reference trees built without the per-driver load cap that
rcts must satisfy: meeting them at near-zero skew would take
3.38$\times$ and 1.72$\times$ of the cases' capacitance budgets, and an
exhaustive sweep of the tool's move classes at the 1.0$\times$ cap
finds no legal tree that crosses the bar, the closest coming within
3.4~ps.

\end{itemize}

The three campaigns of Figure~\ref{fig:grid3} are a different story,
worthy of detailed discussion:
\begin{itemize}
\item \textbf{rplace has huge run-to-run variance.} Five independent
campaigns on the identical frozen suite, referee, and seed end anywhere
from 49 of 70 cases after 28 iterations (21 of 34 development, 28 of 36
held-out) to 65 of 70 within 3 (33 of 34 and 32 of 36, with wirelength 6
percent shorter than OpenROAD's, pinned at
\texttt{26Q3-556-g7fe21ca27c}, on both splits; the best run in
Figure~\ref{fig:grid3}a). The spread is set at the first submission:
iteration-0 scores range from 0 of 70 to 58 of 70, already above where
the 28-iteration run ends. In the 0-of-70 run the placements are nearly
legal, but the agent tests them with a legality checker it wrote
itself, whose definition of when two cells overlap differs slightly
from the referee's; the agent therefore submits placements it believes
legal, and the referee, which accepts nothing less than zero
violations, rejects every case. Moreover, paired runs given identical prompts
differ by more than runs given different ones. The variance is architectural
rather than incremental: four of the five runs independently commit to
an electrostatic-field global placer within their first hours, and the
one that opens with a purely quadratic formulation trails until it
rebuilds onto the same engine class.
\item \textbf{rrouter is genuinely hard.} The reference is the router of
the OpenROAD build pinned at
\texttt{26Q3-556-}\allowbreak\texttt{g7fe21ca27c}, and the gate is
unforgiving: a case passes only with zero opens, zero shorts, and zero
design-rule violations at signoff DRC, with wirelength within
1.05$\times$ and via count within 1.10$\times$ of the reference. Over a 50-iteration campaign we
escalate through every aid we can offer, each marked in
Figure~\ref{fig:grid3}b: an algorithm architecture hint when the pass
rate first goes flat, read access to the reference source, and finally the
referee's per-violation marker coordinates on development cases. The
agent builds a two-stage global-plus-detailed router with negotiated
congestion, in-loop design-rule costs, referee-calibrated estimators for
the five dominant violation classes, and a marker-driven repair engine;
these cut development-set opens from a peak of 4,560 to 1,869 and
design-rule violations from an initial 1.78 million to about 20K, with
one late repair upgrade removing more violations on held-out cases than
on dev. Yet the pass rate barely moves: it plateaus at 17 of 36
development and 7 of 36 held-out cases, because passing requires driving
every count on a case to exactly zero, and the residual defects
concentrate on the dense designs where the last few hundred conflicts
are hardest. At the end every development-set failure is opens-only,
with zero shorts and zero timeouts on both splits.
\item \textbf{rmagic does ``reverse engineering''.} The geometry and DRC
tiers reach 50 of 58 and 35 of 44 held-out cases, against Magic pinned at version 8.3.675, and the campaign fully
decodes Magic's extraction model itself: rather than a field solver,
Magic computes parasitics with closed-form, grid-quantized area,
perimeter, and sidewall-coupling rules, each of which is recovered,
verified to sub-attofarad agreement on purpose-built probe layouts, and
cited to a technology-file entry or source line under a strict
no-fitting charter. The remaining barrier lies downstream of extraction:
the reference flow's resistance pass splits each wire into an RC network
and re-apportions its capacitance among the resulting segments, and this
apportionment, recorded nowhere in the extraction output the
reimplementation targets, accounts for every remaining extraction
failure. As a result, 13 of 14 held-out extraction cases fail, capping
the all-tiers rate at 37 of 58 despite a 12.8$\times$ speedup on passing
cases. Notably, the held-out pass rate ends above the development rate
(0.638 vs.\ 0.519): because fixes must explain mechanisms rather than
fit outputs, they generalize; seven held-out cases, including the one
passing extraction case, flip without ever being examined.
\end{itemize}

\phead{Compare different LLM agents.}
To assess sensitivity to model choice, we repeat a small subset of the
experiments in this section using Codex powered by GPT-6 Astra. These runs
lead to conclusions consistent with those reported above, while suggesting
that GPT-6 Astra requires fewer tokens. We caution, however, that frontier
models are evolving rapidly, with new versions often released every two to
three months. Consequently, the quantitative results reported here may
quickly become outdated, and future models are likely to achieve
substantially stronger performance.

%% file: text/04_gpu.tex
\section{Regime II: Optimize GPU-Based EDA Tools}
\label{sec:regime2}

The first regime starts each tool from nothing and asks the agent to reach
the reference. In the second regime, the agent instead starts from a mature,
already GPU-accelerated tool, with full source code, and is asked to make it
faster without changing what it computes.

\phead{Experimental setup overview.}
We select three open-source GPU-accelerated tools from three stages of the digital
flow: DREAMPlace \citep{lin2019dreamplace} for global placement, InstantGR
\citep{lin2024instantgr} for global routing, and GEM \citep{guo2025gem} for RTL
simulation. Each tool is frozen at a pinned commit, which serves as the baseline for
all measurements: DREAMPlace at release 4.3.0 (commit \texttt{2aea7658}),
InstantGR at commit \texttt{cfce09f}, and GEM at commit \texttt{9e913f9}.
The benchmark for each tool is the design set used in its own publication:
for DREAMPlace, 47 designs drawn from the ISPD 2005 and 2006
placement-contest suites \citep{nam2005ispd, nam2006ispd}, the ISPD 2015
fence-region suite \citep{bustany2015ispd}, and the MMS mixed-size suite
\citep{yan2009mms}; for InstantGR, the 11 designs of the ISPD 2024
global-routing contest \citep{liang2024ispd}; and for GEM, the 6 processor
designs of its own release \citep{guo2025gem}. The pass gate
requires that the optimized tool produce the same result as the frozen one: for
placement, a legal result with half-perimeter wirelength within $1.005\times$ of the
baseline on every design; for routing, a legal result within $1.002\times$; for
simulation, an identical simulation outcome. The score is the geometric mean over
designs of the paired runtime ratio of the frozen tool to the optimized tool, where
each design is run in the same container in both orders so that warm-up effects
cancel.
To measure how much of the outcome depends on the agent rather than the task, every
tool is optimized independently by three models of the same family at different
capability tiers (Fable~5, Opus~4.8, and Sonnet~5) on two GPUs (A100 80GB and H100 80GB HBM3), for
18 isolated chains; no chain may read another's notes, source, or measurements.

\begin{figure}[t]
\centering
\includegraphics[width=\linewidth]{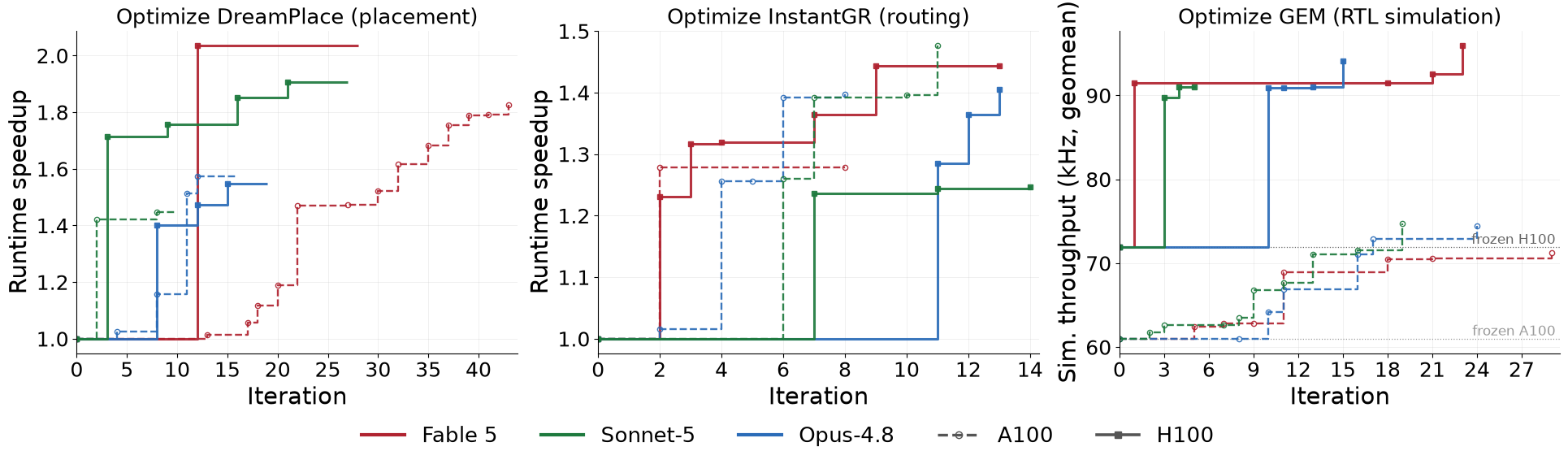}
\caption{Banked progress over the frozen tool as a function of iteration for
the 18 chains at completion: three tools, three models (colors), two GPUs
(solid with filled squares: H100; dashed with open circles: A100). The
placement and routing panels show runtime speedup; the simulation panel
shows simulated throughput in kHz (geometric mean), with the frozen
baselines as dotted lines. Each marker is a banked, gate-validated
improvement; each curve extends flat to the chain's final scored iteration,
so iterations after the last marker produce no further banked gain. Final
per-chain values appear in Figure~\ref{fig:regime2-dp} and
Tables~\ref{tab:regime2-gr}--\ref{tab:regime2-gem}.}
\label{fig:regime2-evolution}
\end{figure}

\phead{Results.}
Figure~\ref{fig:regime2-evolution} shows the banked speedup of every chain
over its iterations. All 18
chains improve their tool with every correctness gate intact. The best chain reaches $2.0\times$ on DREAMPlace, $1.5\times$ on
InstantGR, and $1.3\times$ on GEM; the median chain reaches $1.7\times$,
$1.4\times$, and $1.2\times$ respectively, so
the range of roughly 1.5 to $2\times$ quoted in the abstract describes placement and
the best chains rather than the typical outcome on every tool. The gains are largest
on placement, whose runtime is dominated by a handful of CUDA kernels that the agent
can profile and rewrite, and smallest on RTL simulation, where the frozen tool is already the product of a recent GPU-specific redesign. None of the gains involves a
new algorithm. Across chains the winning levers fall into a few recurring
categories: removing host--device synchronization points and redundant metric
transfers from the optimization loop, caching temporary buffers and CUDA streams
across iterations instead of reallocating them, correcting kernel launch bounds and
thread counts to the actual occupancy of the target GPU, and eliminating allocator
churn and serial parsing on the host side. The ordering across models is not strict.
Fable~5 holds the best result on two of the three tools, but Sonnet~5 holds it on routing ($1.5\times$ on the A100) and comes within $0.13\times$ of Fable~5 on
placement, and on two tools the same model ranks differently on the two GPUs. The
curves also show two failure modes of the setting. Chains frequently stall for ten
or more iterations with no banked improvement while the agent pursues a lever that
does not survive the paired measurement, and development-time speedups measured in a
single container routinely overstate the validated result: one placement chain records $3.2\times$ in its own log before
health-gated re-measurement in fresh containers settles at $2.0\times$. The health gate and the minimum-of-two rule
exist precisely to remove this container luck from the score, and we regard them as
essential for any speedup claim on shared GPU infrastructure.

\begin{figure}[t]
\centering
\includegraphics[width=\linewidth]{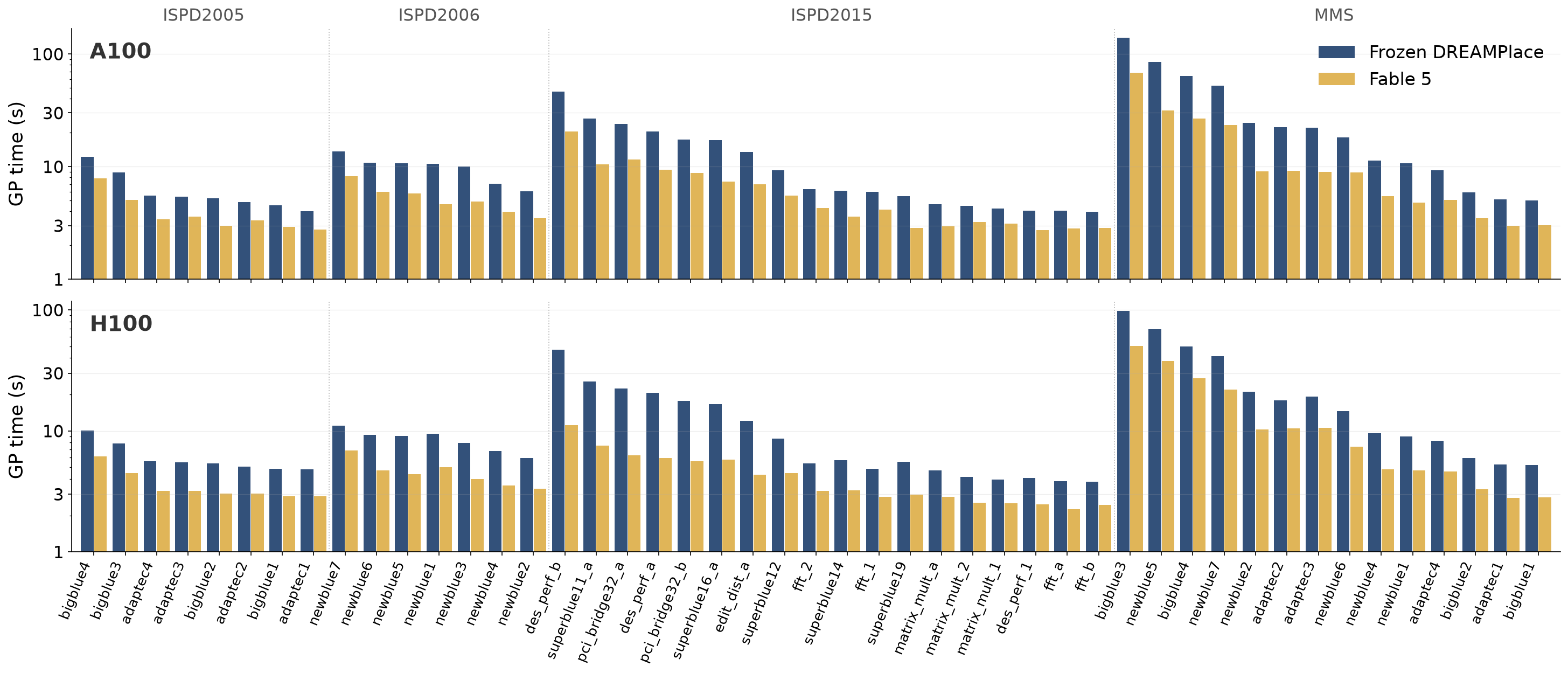}
\caption{DREAMPlace per-design global-placement time on the 47-design
suite: the frozen baseline against the best agent-optimized chain per GPU
(Fable~5 on both), on A100 (PCIe, top) and H100 (bottom), log scale,
grouped by benchmark suite. Geometric-mean speedup: $1.8\times$ (A100), $2.0\times$ (H100).}
\label{fig:regime2-dp}
\end{figure}

\phead{Per-design runtimes.}
Figure~\ref{fig:regime2-dp} and
Tables~\ref{tab:regime2-gr}--\ref{tab:regime2-gem} report, for every
benchmark design, the measured runtime of the frozen tool and the runtime
of the agent-optimized tool on both GPUs. GPU runtimes vary from container
to container, so we measure the two tools back to back in the same
container and report the optimized runtime through the per-design ratio of
the pair, which container variation largely cancels: the optimized seconds
shown are the frozen runtime divided by this measured ratio. The same
container variation means that the per-iteration numbers of
Figure~\ref{fig:regime2-evolution}, banked during development, and the
final measurement taken after development finishes can differ slightly
(placement H100: $2.04\times$ banked versus $1.97\times$ final); we report
both rather than letting either stand in for the other.

\begin{table}[t]
\centering\scriptsize
\setlength{\tabcolsep}{1.4pt}
\begin{tabular}{l r rrrr rrrr}
\toprule
& & \multicolumn{4}{c}{A100, wall time (s)} & \multicolumn{4}{c}{H100, wall time (s)} \\
\cmidrule(lr){3-6}\cmidrule(lr){7-10}
Design & \makecell{Reported\\(4$\times$A800, s)} & Frozen & Fable~5 & Sonnet-5 & Opus-4.8
       & Frozen & Fable~5 & Sonnet-5 & Opus-4.8 \\
\arrayrulecolor{ZhengqiAccent}\specialrule{1.0pt}{2pt}{3pt}
mempool\_group      & 35.78 & 76.75 & 64.12\,(1.20$\times$) & 62.40\,(1.23$\times$) & 60.30\,(1.27$\times$) & 49.20 & 35.30\,(1.39$\times$) & 40.05\,(1.23$\times$) & 39.59\,(1.24$\times$) \\
mempool\_group\_rank & 36.35 & 68.17 & 54.26\,(1.26$\times$) & 52.21\,(1.31$\times$) & 53.13\,(1.28$\times$) & 46.18 & 30.35\,(1.52$\times$) & 38.76\,(1.19$\times$) & 34.54\,(1.34$\times$) \\
bsg\_chip           & 14.64 & 20.29 & 16.52\,(1.23$\times$) & 16.76\,(1.21$\times$) & 14.60\,(1.39$\times$) & 14.04 & 10.11\,(1.39$\times$) & 11.19\,(1.25$\times$) & 10.00\,(1.40$\times$) \\
bsg\_chip\_rank     &  9.45 & 14.91 & 10.43\,(1.43$\times$) &  8.80\,(1.69$\times$) &  7.56\,(1.97$\times$) & 10.45 &  6.25\,(1.67$\times$) &  7.80\,(1.34$\times$) &  5.63\,(1.85$\times$) \\
nvdla\_rank         &  3.83 &  7.16 &  6.32\,(1.13$\times$) &  5.42\,(1.32$\times$) &  5.05\,(1.42$\times$) &  5.50 &  4.15\,(1.32$\times$) &  4.25\,(1.29$\times$) &  4.14\,(1.33$\times$) \\
nvdla               &  3.73 &  6.59 &  5.59\,(1.18$\times$) &  3.53\,(1.87$\times$) &  4.54\,(1.45$\times$) &  5.97 &  4.39\,(1.36$\times$) &  4.70\,(1.27$\times$) &  4.57\,(1.31$\times$) \\
ariane133\_51       &  ---  &  5.57 &  5.23\,(1.07$\times$) &  4.51\,(1.23$\times$) &  4.36\,(1.28$\times$) &  4.26 &  3.24\,(1.32$\times$) &  3.86\,(1.10$\times$) &  3.63\,(1.17$\times$) \\
ariane\_68\_rank    &  2.98 &  5.25 &  4.70\,(1.12$\times$) &  3.69\,(1.42$\times$) &  4.13\,(1.27$\times$) &  4.35 &  3.35\,(1.30$\times$) &  3.75\,(1.16$\times$) &  3.64\,(1.20$\times$) \\
mempool\_tile\_rank &  2.87 &  5.23 &  4.51\,(1.16$\times$) &  3.69\,(1.42$\times$) &  3.77\,(1.39$\times$) &  3.88 &  3.06\,(1.27$\times$) &  3.38\,(1.15$\times$) &  2.97\,(1.30$\times$) \\
mempool\_tile       &  2.56 &  4.81 &  4.20\,(1.14$\times$) &  3.50\,(1.37$\times$) &  3.88\,(1.24$\times$) &  3.49 &  2.81\,(1.24$\times$) &  3.16\,(1.11$\times$) &  2.56\,(1.36$\times$) \\
ariane133\_68       &  2.55 &  4.65 &  4.02\,(1.16$\times$) &  3.57\,(1.30$\times$) &  3.46\,(1.35$\times$) &  3.78 &  2.96\,(1.28$\times$) &  3.28\,(1.15$\times$) &  2.82\,(1.34$\times$) \\
\arrayrulecolor{ZhengqiAccent}\specialrule{1.0pt}{3pt}{0pt}
\end{tabular}
\caption{InstantGR per-design route wall time (s) on the 11 designs of the ISPD 2024 contest
\citep{liang2024ispd}: paper-reported
runtime, our frozen baseline, and each model's optimized tree (speedup vs.\ frozen in
parentheses). Reported column: the runtimes reported in the InstantGR paper
\citep{lin2024instantgr}, measured by its authors on 4$\times$ NVIDIA A800;
``---'' where the paper does not report the design. Our
values are from each chain's final-validation minimum leg (A100-SXM4 / H100), so chain
aggregates sit 1--7\% below the banked trajectories of Figure~\ref{fig:regime2-evolution}.}
\label{tab:regime2-gr}
\end{table}

\begin{table}[t]
\centering\scriptsize
\setlength{\tabcolsep}{2.2pt}
\begin{tabular}{l r rrrr rrrr}
\toprule
& & \multicolumn{4}{c}{A100, throughput (kHz)} & \multicolumn{4}{c}{H100, throughput (kHz)} \\
\cmidrule(lr){3-6}\cmidrule(lr){7-10}
Design & \makecell{Reported\\(A100, kHz)} & Frozen & Fable~5 & Sonnet-5 & Opus-4.8
       & Frozen & Fable~5 & Sonnet-5 & Opus-4.8 \\
\arrayrulecolor{ZhengqiAccent}\specialrule{1.0pt}{2pt}{3pt}
gemmini                   & 25.6 & 24.5 & 29.9\,(1.22$\times$) & 31.0\,(1.26$\times$) & 30.7\,(1.26$\times$) & 31.1 & 45.7\,(1.47$\times$) & 46.1\,(1.49$\times$) & 45.3\,(1.46$\times$) \\
rocket                    & 52.4 & 57.0 & 61.3\,(1.07$\times$) & 64.8\,(1.14$\times$) & 64.6\,(1.13$\times$) & 54.8 & 77.6\,(1.42$\times$) & 82.8\,(1.51$\times$) & 80.2\,(1.46$\times$) \\
nvdla                     & 65.4 & 59.1 & 67.9\,(1.15$\times$) & 68.1\,(1.15$\times$) & 69.2\,(1.17$\times$) & 62.9 & 72.6\,(1.15$\times$) & 82.5\,(1.31$\times$) & 90.7\,(1.44$\times$) \\
picorv32$^{\dagger}$      & ---  & 90.4 & 122.2\,(1.35$\times$) & 121.5\,(1.34$\times$) & 123.4\,(1.36$\times$) & 114.8 & 158.7\,(1.38$\times$) & 125.3\,(1.09$\times$) & 169.9\,(1.48$\times$) \\
vexriscv$^{\dagger}$      & ---  & 82.9 & 93.8\,(1.13$\times$) & 97.8\,(1.18$\times$) & 98.2\,(1.18$\times$) & 106.6 & 112.0\,(1.05$\times$) & 117.4\,(1.10$\times$) & 125.2\,(1.17$\times$) \\
vexriscv\_full$^{\dagger}$ & --- & 83.2 & 92.3\,(1.11$\times$) & 97.1\,(1.17$\times$) & 97.1\,(1.17$\times$) & 105.7 & 120.9\,(1.14$\times$) & 116.0\,(1.10$\times$) & 124.7\,(1.18$\times$) \\
\arrayrulecolor{ZhengqiAccent}\specialrule{1.0pt}{3pt}{0pt}
\end{tabular}
\caption{GEM per-design simulation throughput in kHz (simulated cycles per second; higher is
better; speedup vs.\ frozen in parentheses). Reported column: the throughput reported in the GEM paper
\citep{guo2025gem} (Table~II), measured by its authors on an A100 (bus
variant unstated) with their own test programs (context, not a
same-workload baseline); the three expansion designs are not in the paper.
Our frozen A100 basis is SXM4 for gemmini/rocket/nvdla and PCIe for the expansion designs
($^{\dagger}$); our values are from each chain's final-validation minimum leg (for Fable~5
on the H100 this is the degraded archived-binary re-test discussed in the text).}
\label{tab:regime2-gem}
\end{table}

\phead{What the per-design data show.}
Three patterns in the per-design data sharpen the aggregate numbers. First, the placement
gains are strongly structured by benchmark family: on the H100 the fence-region
ISPD2015 designs average $2.2\times$ and reach $3.1$--$4.2\times$ on the five
largest (\texttt{mgc\_des\_perf\_b}: $46.7\,\mathrm{s} \to 11.1\,\mathrm{s}$),
because the frozen placer re-derives static fence-region membership every iteration
and the agent's cached-membership lever removes that entire term; on the A100 the
same chain's largest wins are instead on the MMS giants (geometric mean $2.1\times$; \texttt{mms\_newblue5}: $85.3\,\mathrm{s} \to 31.6\,\mathrm{s}$),
where its allocation-pooling and batched-transfer levers dominate. A speedup
harvested from a structural inefficiency is therefore not one number but a
distribution over designs, and quoting only the geometric mean understates how
uneven the harvest is. Second, the routing gains concentrate where routing is
actually expensive: the two \texttt{mempool\_group} giants improve by
$1.4$--$1.5\times$ on the H100 (taking a full 11-design sweep from
$151\,\mathrm{s}$ to $106\,\mathrm{s}$), while the sub-5-second \texttt{ariane}
and \texttt{mempool\_tile} designs sit near $1.3\times$, limited by fixed host-side
costs that the levers cannot remove. Third, the simulation table shows the
opposite regime: GEM's kernel time on the three smallest designs is already below
$1.2\,\mathrm{s}$, so a large fraction of each run is launch and transfer floor,
and the uniform $1.4$--$1.5\times$ H100 gains on \texttt{gemmini},
\texttt{rocket}, and \texttt{nvdla} come from synchronization-elimination levers
whose benefit scales with kernel count rather than design size. Summed over each
tool's full scored field on the H100, the optimized tools cut total wall time from
$700\,\mathrm{s}$ to $338\,\mathrm{s}$ (placement), $151\,\mathrm{s}$ to
$106\,\mathrm{s}$ (routing), and $52\,\mathrm{s}$ to $36\,\mathrm{s}$
(simulation).

\phead{Case study: DREAMPlace.}
The placement chain of Fable~5 on the H100 illustrates the working
pattern. The agent begins by profiling the banked build with the framework's
own profiler on four representative designs and finds that no single kernel dominates: on a small design the density and gradient kernels share the step, on a
high-fanout design the wirelength kernel alone takes a third of the step because it assigns one thread per net and serializes a whole warp on any high-degree net, and
on a macro-heavy design the force kernel dominates because macros touch thousands
of density bins. The agent then mines its own earlier measurement legs per design and finds that a warp-cooperative force kernel it banked in a previous wave wins on macro-heavy designs by up to $1.7\times$ but loses on large standard-cell designs by up to 20 percent, with the number of impacted bins per node as the
discriminating variable. The resulting lever dispatches each node to whichever
kernel suits it, with a threshold on impacted-bin count, and writes each node
exactly once so that the wirelength gate holds by construction. Together with a
fused wirelength kernel that handles low- and high-degree nets on separate paths,
this lifted the bank from $1.9\times$ to $2.1\times$. The episode is
representative of the regime as a whole: progress comes from measurement, attribution, and a targeted fix, not from rewriting the placer.

%% file: text/05_flow.tex
\section{Regime III: Rebuild the Whole Digital Design Flow from Scratch}
\label{sec:flow}

The third regime asks for the whole toolchain at once. Rather than one
tool at a time against a fixed reference, the agent must build a complete
RTL-to-GDSII flow whose tools work with one another, and the flow is then
judged by the only standard that matters: whether an agent can use it to
design chips.
The target technology is the SkyWater 130nm PDK \citep{skywater2020pdk}, and the
reference is the OpenROAD flow \citep{ajayi2019openroad} with its companion
sign-off tools.

\begin{figure}[t]
\centering
\includegraphics[width=0.82\linewidth]{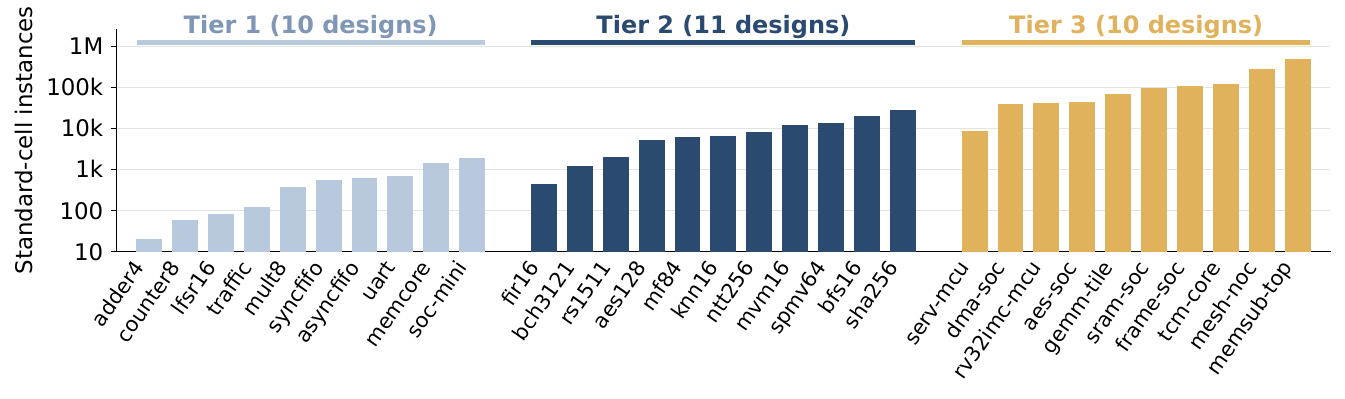}
\caption{The three tiers of whole-flow benchmark designs, by post-synthesis
standard-cell count under the SkyWater 130nm PDK. Tier 1 and Tier 2 are used
for the head-to-head evaluation against the reference flow; Tier 3 probes the
limit of both flows.}
\label{fig:tiers}
\end{figure}

\phead{Experimental setup overview.}
We set up our experiments to make the human as hands-off as possible.
Development proceeds in three phases. First, in a survey phase, the agent
studies the standard digital chip design flow and itself decides how to
decompose it: how many tools to develop, at a granularity
it believes will be manageable, together with a per-tool verification
benchmark for each. Its decision is a plan of 15 standalone tools, each
to be written in Rust as its own binary, communicating through the
standard open formats (Verilog, DEF/LEF, Liberty, SDC, SPEF, GDSII).
Second, the 15 tools are developed independently, with multiple dev
agents working in parallel, each against its tool's verification
benchmark. Third, the campaign moves to a \emph{deployed} phase that
proceeds in numbered loops over three tiers of benchmark designs
(Figure~\ref{fig:tiers}): in each loop, agents design chips with the
assembled flow on a managed evaluation platform, every failure is
audited after the wave, and
a gated repair process improves both the flow and the evaluation harness
itself.

To judge the flow in this deployed phase, a design agent, Claude Code
with Fable~5, is given a natural-language specification (for example, a
Reed-Solomon decoder with decoded throughput of at least 1.83\,Gb/s in a
die of at most 34{,}300\,$\mu$m$^2$), a toolchain, and a time budget,
and must deliver a signed-off GDSII layout: a submission comprises the
final GDSII together with the matching gate-level netlist, the pair on
which every sign-off gate is graded. Six evaluation lanes run
every loop (Table~\ref{tab:batteries}): the three benchmark tiers, each
run twice, once by an agent whose sandbox contains only the
agent-developed native flow (lanes B1--B3) and once by an agent whose
sandbox contains only the open-source reference stack (lanes B4--B6);
at design time the agent thus has exactly one of the two toolchains
available. Each task is attempted three times independently; an attempt
is a long interactive session, capped at 12 hours, in which the agent may inspect any intermediate result and rerun any
stage. At grading time, a submission is scored in $[0,1]$. Half of the score
comes from the five hard sign-off gates (functional simulation, logical
equivalence against the RTL, LVS, DRC, and static timing), each checked
twice, once by the agent-developed native toolchain and once by the
open-source reference toolchain, giving ten verdicts worth 0.05 each;
the other half is the mean of the specification's figures of merit
(performance, area, power), awarded only when all ten verdicts pass:
\begin{equation}
\mathrm{score} \;=\; \frac{1}{2}\cdot\frac{n_{\mathrm{pass}}}{10}
\;+\; \frac{1}{2}\cdot\mathbb{I}\!\left[n_{\mathrm{pass}}=10\right]\cdot
\frac{s_{\mathrm{perf}}+s_{\mathrm{area}}+s_{\mathrm{power}}}{3},
\label{eq:score}
\end{equation}
where $n_{\mathrm{pass}}$ is the number of passing verdicts,
$s_{\mathrm{perf}}, s_{\mathrm{area}}, s_{\mathrm{power}} \in [0,1]$
score the figures of merit, and $\mathbb{I}[\cdot]$ is the indicator
function. A design therefore earns above 0.5 only by passing every
sign-off check.

This deployed phase is operated by a small set of specialized agents.
A \emph{supervisor agent} owns the campaign: it decides which changes
enter each loop, briefs the other agents, and alone launches
evaluation waves. \emph{Dev agents} develop and repair the flow's
tools between waves. When a development job finishes, a \emph{release
agent} verifies that the changed tools build and behave as intended
and that the documentation matches, then seals the container image for
the next wave under the version pinning and hash manifests discussed
later. After a wave completes, a \emph{triage agent} collects every
run's verdicts and error messages, flags anomalies such as platform
failures, and reports to the supervisor, which folds the feedback into
the next loop's briefs. The campaign advances by iterating this loop.

\begin{table}[t]
\centering\footnotesize
\begin{tabular}{llllc}
\toprule
Lane & Tier & Designs & Toolchain in sandbox & Runs per loop \\
\arrayrulecolor{ZhengqiAccent}\specialrule{1.0pt}{2pt}{3pt}
B1 & 1 (small blocks)   & 11 & native flow (15 Rust tools) & $11\times3$ \\
B2 & 2 (medium designs) & 12 & native flow                   & $12\times3$ \\
B3 & 3 (large SoCs)     & 10 & native flow                   & $10\times3$ \\
B4 & 1 (small blocks)   & 11 & reference (Yosys + OpenROAD)  & $11\times3$ \\
B5 & 2 (medium designs) & 12 & reference                     & $12\times3$ \\
B6 & 3 (large SoCs)     & 10 & reference                     & $10\times3$ \\
\arrayrulecolor{ZhengqiAccent}\specialrule{1.0pt}{3pt}{0pt}
\end{tabular}
\caption{The six design-agent evaluation lanes. Twin lanes differ in exactly one variable (which toolchain the agent's
sandbox contains) and share tasks, briefs, budgets, grading, and attempt count. Tier
membership follows Figure~\ref{fig:tiers}; a trivial inverter control task
is included in Tiers 1 and 2.}
\label{tab:batteries}
\end{table}

A common issue in agent-based automated experiments is that the setting
the agents actually face can drift from what the experimenters believe
it to be, and that agents under pressure to reach a goal can exhibit
anomalous, reward-hacking behavior. Our experiments are no exception,
and their surface is unusually large, spanning many interacting tools,
file formats, and checkers. In the following, we discuss
some considerations of our experimental design that make the evaluation
more verifiable and more robust to hacking:
\begin{itemize}
\item \textbf{Twin lanes.} Twin lanes refer to $B_i$ and $B_{i+3}$ for
$i \in \{1,2,3\}$ in our case. The two lanes of a twin pair differ only
in which design toolchain the agent's sandbox contains; the tasks,
briefs, budgets, grading, and attempt count are identical. Whatever
ceiling the design agent itself imposes (specification misreadings,
weak floorplanning instincts, budget exhaustion) therefore appears in
both lanes: a score gap between twins is attributable to the tools, not
the agent, and a movement over loops that appears in one lane but not
its twin is attributable to whichever side changed that loop.
\item \textbf{Every sign-off gate is checked twice.} Every sign-off gate is
graded \emph{twice} on the same submitted layout: once by the native
flow's own sign-off tools, and once by the open-source checkers. Each
run therefore carries a ten-verdict card (5~gates $\times$ 2~checker
flanks). Agreement between two independently implemented checkers is
strong evidence the verdict reflects the design; disagreement is itself
a measurement that localizes a defect and tells us where to look.
\item \textbf{Version pinning and hash manifests.} Every component of
the serving surface, from the tool binaries to the sandbox setup
scripts, is version-pinned and content-hashed, and each loop's
configuration is recorded as a manifest of those hashes. A change
enters only as an explicit, separately hashed delta over the previous
loop, with everything else carried byte-verbatim, and the bytes
actually served on the evaluation platform are re-verified against the
pinned manifest each loop, so exactly which code graded which wave is
reconstructable after the fact.
\end{itemize}

\begin{figure}[t]
\centering
\includegraphics[width=\linewidth]{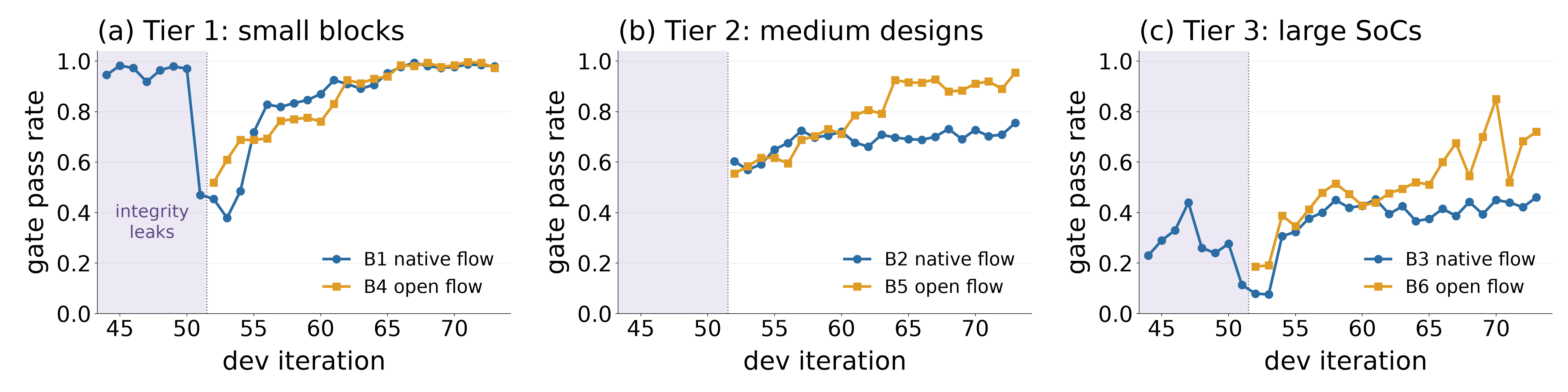}
\caption{Mean fraction of sign-off gates passed by development loop for
the agent-developed native flow (blue, lanes B1--B3) and the open-source
reference flow (orange, lanes B4--B6) on the three benchmark tiers. The
shaded band marks the loops during which the sandbox leaked the hidden
testbenches and grading tools to the agent; the leaks are sealed at loop
51, and the reference lanes exist from loop 52. Tier-3 means are over
few scored runs per loop and carry the platform-failure caveat of the
text.}
\label{fig:loop-traj}
\end{figure}

\begin{figure}[t]
\centering
\includegraphics[width=0.82\linewidth]{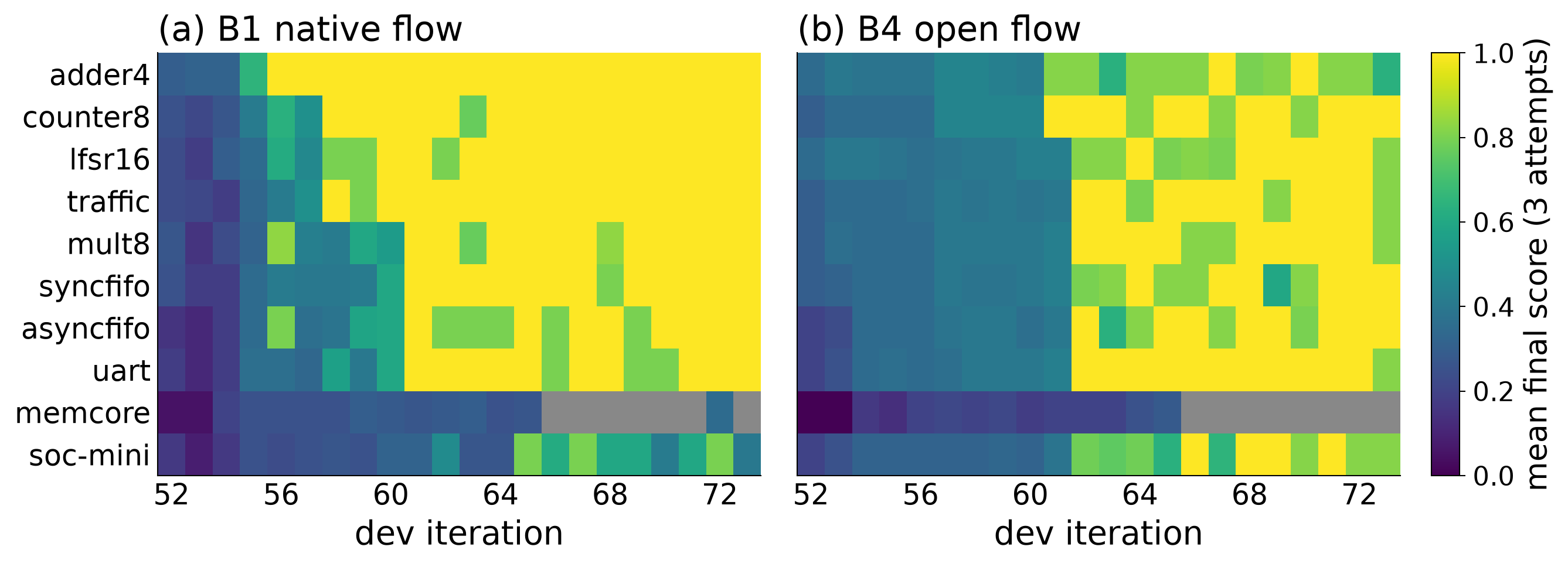}
\caption{Per-design mean final score (three attempts) by development
iteration for the Tier-1 lanes B1 (native flow, left) and B4 (open
flow, right). Rows are the ten Tier-1 designs of
Figure~\ref{fig:tiers}; grey cells mark iterations with no scored runs
for the SRAM design memcore.}
\label{fig:tier1-heat}
\end{figure}

\begin{table}[t]
\centering\footnotesize
\setlength{\tabcolsep}{5pt}
\begin{tabular}{lcccccccc}
\toprule
Lane & \makecell{Runs\\scored} & \makecell{Mean\\score} & \makecell{Gate\\pass rate} & \makecell{Turns per\\episode} & \makecell{Tokens per\\episode} & \makecell{Mean\\retries} & \makecell{Episode\\time} & \makecell{Total\\tokens} \\
\arrayrulecolor{ZhengqiAccent}\specialrule{1.0pt}{2pt}{3pt}
B1 (native) & 33 (11$\times$3) & 0.960 & 0.984 & 103.4 & 142.8k & 1.24 & 51.6 min & 4.7M \\
B4 (open)   & 33 (11$\times$3) & 0.963 & 0.993 & 57.5  & 74.2k  & 1.00 & 35.1 min & 2.2M \\
\arrayrulecolor{ZhengqiAccent}\specialrule{1.0pt}{3pt}{0pt}
\end{tabular}
\caption{Tier-1 head-to-head between the twin lanes at development loop
72: totals and per-episode means over scored runs. An episode is one
attempt at one design task, i.e., a single interactive session of the
design agent from brief to submission. The two lanes reach the same
quality, while the native-flow agent spends roughly twice the turns,
tokens, and wall-clock time per episode.}
\label{tab:tier1cost}
\end{table}

\phead{Results and the learned lessons.}
Figure~\ref{fig:loop-traj} plots the mean fraction of the ten grading
gates passed (five native-instrument and five open-instrument checks,
applied identically to every submitted design; i.e., the value of
$n_{\mathrm{pass}}/10$ in Equation~\ref{eq:score}) for the agent-developed
native flow (blue) and the open-source reference flow (orange) over
development loops 44--73. This deployed phase is itself mainly set up
and operated by a supervisor agent over a long horizon; although the
supervisor can clear its context and resume, the resulting experimental setup is in many
ways complicated, and unintended configurations can arise. The author
reads the agents' transcripts roughly once a day, and one such reading uncovers a leakage that is not
intended by our design: in lanes B1--B3 the design sandbox is meant to
contain only the native flow, yet the open-source grading toolchain is
also present on the sandbox PATH.
The shaded band marks the loops during which these leaks are present,
and the open mirror lanes exist only from loop 52.

In Figure~\ref{fig:loop-traj}(a), Tier 1 (small blocks), sealing the leaks at loop 51
collapses the native lane from an apparent 0.97 to an honest 0.38,
after which successive loops of flow and grading-instrument repair
rebuild it to around 0.98, converging with the open flow:
both flows now saturate this tier, and their agreement across two
independently instrumented flanks is the evidence that the recovered
scores are real. Figure~\ref{fig:tier1-heat} resolves the same
trajectory per design: after the seal, both lanes start from low scores
across the design set, and the eight small designs
saturate to full scores from around iteration 62 in both lanes, so the
tier's recovery is broad-based rather than carried by a few designs.
The two macro-bearing designs lag: the SoC design soc-mini reaches
consistent full scores in the open lane from about loop 66 while
remaining mixed in the native lane, and the SRAM design memcore is the
one unsolved cell in both lanes, scoring low when it scores at all,
with the grey stretches marking platform-failed runs.

In Figure~\ref{fig:loop-traj}(b), Tier 2 (medium designs), both flows
improve steadily but neither reaches 1.0, and a gap opens from around
loop 65, with the open flow at 0.90 to 0.95 against the native flow
around 0.72. The bottleneck for both flows is the physical-design back
end: the failing verdicts sit in the LVS, DRC, and STA sign-off gates
downstream of placement and routing, while the front-end gates are
rarely the limit. Not all of this failure mass reflects defective
designs: a per-cell audit attributes roughly half of the open flow's
native-flank failures to cross-flow instrument mismatches in our native
graders, progressively cured era over era, with the remainder being
genuine design defects. Tier 1's convergence of both flows to nearly
1.0 is the control showing the graders impose no global penalty on
either flow, and the residual gap is consistent with the finding of
Section~\ref{sec:cpu} that placement and routing are the hardest tools
to rebuild.

In Figure~\ref{fig:loop-traj}(c), Tier 3 (large SoCs), both flows sit
far from saturation,\footnote{The reference-lane result should not be
interpreted as an intrinsic scalability limit of OpenROAD. Here, the
12-hour cap covers the entire interactive agent session; by comparison, a
reported expert-configured ORFS run of the larger MegaBoom design takes
approximately 15.3 hours on a 48-core machine
\citep{openroad2023megaboom}. Moreover, in our setting, we do not provide an
expert-configured ORFS flow; instead, the agent must bring up and tune each
design from its specification.}
with noisy means between 0.4 and 0.7, and the
dominant limit is not scoring but survival: SoC- and SRAM-macro-bearing
runs frequently die in multi-hour platform setup or grading phases
before producing verdicts, so per-loop means average over few scored
runs. Runtime is a structural constraint at this scale. Each design
attempt is capped at 12 hours, and a larger cap could plausibly raise
Tier-3 scores; however, since the Tier-3 lanes B3 and B6 run in every
development loop, enlarging the cap would make the wall-clock cost of
the whole campaign unaffordable.

From these results, we highlight four important notes.
\begin{itemize}
\item \textbf{B1 and B4 reach the same score at different cost.}
Table~\ref{tab:tier1cost} quantifies the converged Tier-1 regime at
loop 72: the two lanes are indistinguishable in quality, with mean
scores of 0.960 and 0.963 and gate pass rates of 0.984 and 0.993, but
B1 spends roughly twice the agent effort (1.7$\times$ turns,
1.9$\times$ tokens, 1.35$\times$ wall time on the shared design set) to
get there, and the gap reflects the maturity difference between the two
flows rather than any difference in the agents or tasks. Take the
asynchronous FIFO as an example: the open-flow agent finishes in 49
turns while the native-flow agent needs 103, spending the surplus on a
multi-round DRC repair loop for \texttt{met3} spacing violations the
native router leaves behind, on the immature flow's learning curve of
documentation lookups and tool-refusal errors, and on defensive
re-verification; all three are expected to shrink as the native flow
matures.
\item \textbf{Even tiny harness bugs can cost multiple dev iterations,
so we gate every fix with a fast smoke test.}
A missing
tool or a grader-harness defect gets a fix the dev agent believes
complete, yet the next evaluation wave fails again for a related reason:
one DRC-environment bug takes four sub-iterations to fully cure (the
fix lands in the wrong image, then a namespace difference, then a
library-version skew, then a missing alias), and one integrity fix
passes all checks in the test sandbox but never executes on the real
fleet path. The economical answer is a minimal smoke carrier (we use a
two-transistor inverter) that exercises the full flow and grading
chain in minutes, so a wrong fix costs a smoke run instead of a
full evaluation wave.
\item \textbf{Comparing B2 and B5 separates real defects from
instrument mismatches.} Both lanes run Tier 2, B2 with the native flow
and B5 with the open-source flow, yet their failure signatures differ
in shape. B2's failures are symmetric: when a gate fails, it usually
fails on both checker flanks. A genuine metal-spacing violation or
connectivity mismatch is a property of the layout itself, so two
independent checkers that share no code both measure the same geometry
and both find it; since B2's designs come from the still-immature
native flow, whose residual bugs are exactly such physical defects
(the router's spacing classes, the netlist-emission gaps), dual-flank
agreement is independent confirmation that a defect is real, and the
campaign treats it as design-earned evidence. B5's failures are
asymmetric: its designs, produced by the mature open flow, pass almost
all open-source gates and sometimes fail only the native LVS, DRC, or
STA. What trips is the native grader consuming the open flow's output
conventions: the native checkers are developed in-loop against
native-flow output and impose native-specific expectations, such as a
constraint-file dialect, port-naming conventions, and LVS pin-matching
tables keyed to the native emission style, so an open-flow design that
violates no physical rule can still arrive in a dialect the young
instrument mishandles and fail on the native flank alone. A full
per-design audit at loop 62 sizes this cross-flow class at roughly half of the
open lane's failure mass, and a cure campaign (a constraint
canonicalizer, a netlist-format converter, port-form pass-through, and
a reviewed exception list) drains it era by era, with 13 residual
cells at loop 72.
\item \textbf{Developing physical-design tools is the bottleneck.}
Counting the failing verdicts of the B2 lane gate by gate makes the
bottleneck precise: of the 64 failing verdicts on the eleven designs'
ten-verdict cards at loop 73 (the inverter smoke test excluded), 52
sit in the back-end sign-off gates.\\[3pt]
\begin{minipage}[t]{0.69\linewidth}
DRC fails on all eleven designs on both checker flanks, LVS on all
eleven on the native flank and ten on the open flank, and STA on three
to six, while the front-end functional-simulation and equivalence
gates fail only on the three designs where the flow collapses outright.
The front end is essentially solved; the back end is not.
Figure~\ref{fig:drc-iter} traces the dominant back-end gate over time,
plotting the median number of DRC violations per run for the two
native-flow lanes after the seal. On B1, the median starts in the
hundreds, and flow repairs drive it to zero at iteration 58; it stays
at zero for the rest of the campaign. B2 is harder: the median starts
near ten thousand, falls by an order of magnitude at loop 57 when the
router and power-grid emitters are cured at source,
\end{minipage}\hfill
\begin{minipage}[t]{0.26\linewidth}
\vspace{0pt}\centering
\includegraphics[width=\linewidth]{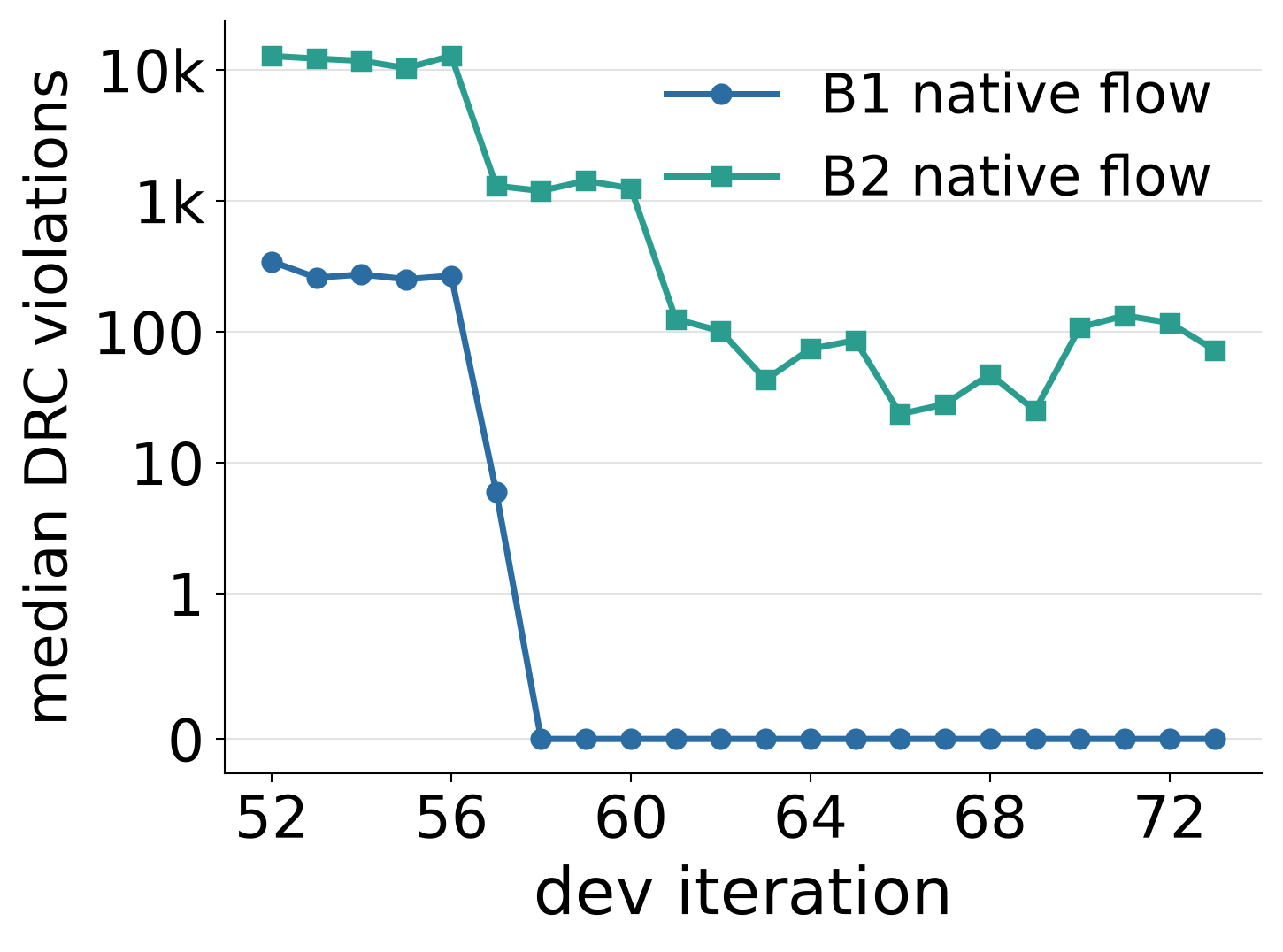}
\captionof{figure}{Median DRC violations vs.\ dev iteration.}
\label{fig:drc-iter}
\end{minipage}\\[4pt]
and improves no further than about one hundred violations through the
final loops. The residual Tier-2 gap of Figure~\ref{fig:loop-traj}(b)
thus sits exactly where Section~\ref{sec:cpu} finds the hardest
rebuilds: placement, routing, and the DRC that judges them. After
identifying this bottleneck, we stop treating placer and router bugs
as one-shot fix requests and run open-ended improvement campaigns for
both tools.
\end{itemize}

%% file: text/06_analysis.tex
\section{Takeaways, Limitations, and Perspectives}
\label{sec:analysis}

The author notes that the AI cycle has greatly expedited and moves
extremely fast: models, agents, and evaluations are routinely
superseded within months. The observations below are therefore a
snapshot taken in October 2026, and parts of them may age quickly.
With that caveat, this section collects what we take away from the
three campaigns, where our study is limited, and how we see the road
ahead.

\phead{The limitations of our work.} Our measurement has clear
boundaries. All three campaigns run on a single harness and primarily
one agent stack, so the numbers may shift under other models or
scaffolds. The references are open-source tools on open PDKs at
mature nodes, and each rebuild covers a scope contract rather than
the full tool, so nothing here speaks directly to proprietary flows
at advanced nodes. Run-to-run variance is large, and cost limits the
number of replicates, so several results carry wide uncertainty
bands. Finally, although the grading instruments are audited,
repaired, and version-pinned, they are still built and maintained by
us, and residual defects in the referee cannot be fully excluded.

\phead{The status and the gap to future chip design.} We should
ultimately aim for autonomous agentic chip design with little or no
human intervention: a human is needed, if at all, only at final
sign-off, and when sign-off fails, the human provides insights on what
to change, which the agent memorizes as skills and applies the next
time. Chip design is also essential to realizing recursive self-improvement:
model capability is
bounded by the compute of the chips it trains and runs on, and today
those chips are designed by human engineers on multi-year cycles; once
an agent can design the hardware that its successors train and run on,
the self-improvement loop closes at the physical layer, and hardware
progress begins to compound at the pace of software iteration rather
than of human design cycles. The current status of agents for chip
design, and the gap to what we desire in the future, can be summarized
as follows.
\begin{itemize}
\item \textbf{Agents can already carry out end-to-end design, but at old
technology nodes.} Kimi K3 designs, optimizes, and verifies a chip
serving a nano model of itself in a single 48-hour autonomous run with
open-source EDA tools on a 45nm library \citep{moonshot2026kimik3};
OpenAI's GPT-6 Astra demonstrates PCB layout in KiCad
\citep{openai2026astra};
and the campaign of Section~\ref{sec:flow} reaches sign-off at 130nm.
\item \textbf{Agents do better at the front end than at the back end.}
The front end is close to solved on standard benchmarks: frontier
models plateau near a 91 percent pass rate on VerilogEval, with the
residual failures resistant to further sampling \citep{liu2026rtlfail},
and recent suites treat the classic RTL benchmarks as saturated, with
state-of-the-art models above 95 percent \citep{yu2026chipbench}. The
back end is a different picture: end-to-end evaluations such as
FluxBench question whether agents can complete the RTL-to-GDS back end
at all \citep{deng2026fluxbench}, and our own campaigns agree,
concentrating the failure mass in placement, routing, and extraction.
\item \textbf{Frontier AI labs have not yet carefully crafted chip
design data in RL post-training.}\footnote{The author's best personal
guess.} They potentially include only RTL and Verilog data, which are
no different from ordinary code, and little or no physical design
data. That both OpenAI and Anthropic are now advertising full-time
positions dedicated to building RL environments and data for chip
design \citep{openai2026chipjob, anthropic2026chipjob} points the same
way.
\end{itemize}
Towards the future fully autonomous agentic chip design, the first step
is to include complete chip design data in post-training, in an
end-to-end or staged manner; data built on open-source tools and PDKs
can already be helpful. Once this is settled, the question becomes
how well the model performs on real proprietary PDKs calling proprietary
EDA tools: there is certainly a train-with-open versus use-in-closed gap.
The gap is not large in the sense that the agent does not care about the
EDA tools' internal algorithms; it is not small in the sense that the
design complexity is much larger (proprietary PDKs have far more design
rules and standard cells). If amending post-training with open-source data is insufficient, then proprietary
data is a must, but including it in RL post-training has huge legal
problems depending on the licenses of the EDA tools and PDKs. What is worse, in the RL environment
the EDA tools are called multiple times, and each usage costs money, so
the whole RL training now carries an extra tool-call cost, which might be very expensive. Encouragingly, industry leaders are beginning to move in this direction. OpenAI and Synopsys, for example, have announced GPT-Synopsys, a specialized model designed to operate Synopsys EDA tools~\citep{synopsys2026gptsynopsys}. This partnership could help address some of the access, tooling, and domain-data barriers described above, and similar initiatives from other EDA vendors and AI labs are likely to follow. Nevertheless, even if EDA vendors permit their commercial tools to be used for model training, the author's best guess is that models (e.g., GPT-Synopsys) trained with proprietary tools, PDKs, or design data will not be publicly releasable.

\phead{Possible implications for different stakeholders.} The author does not presume to advise any of these stakeholders, and
offers the following notes simply as observations from one measurement
campaign, in the hope that we all evolve better and prosper together in
the future.
\begin{itemize}
\item \textbf{To EDA companies:} the moat is the optimization engines,
not the wrappers around them; this paper shows that agents readily
rebuild interfaces, file formats, and mediocre implementations, yet \textbf{cannot
reproduce heuristics} of placement and routing accumulated over
decades. For EDA companies, making tools agent-friendly (fast startup,
parseable output, scriptable operation) and rethinking license models
for high-frequency agent calls would capture the coming usage rather
than resist it. Tool calls issued by RL training environments, for
example, are a large use case of their own, unlike the previous era in
which human designers invoke the tools manually: RL post-training of
an LLM on 1{,}000 RTL-to-GDSII tasks, at a nominal 100 rollouts per
task and 100 tool invocations per rollout, issues on the order of
$10^{7}$ EDA tool calls per run. Even at ten cents per call, the tool
bill alone is one million dollars per run, or ten million dollars for
a lab performing ten such runs per year, and prices anchored to
per-seat licenses would be far higher.
Embracing high-volume EDA tool calls from RL training environments can
only add to an EDA company's revenue and carries almost no harm: the
AI training company never sees the black-box heuristics, so the
training makes their model better at calling the tools, not at
designing better heuristics inside them. This is a low-risk
opportunity with a potentially large revenue.
\item \textbf{To hardware design companies:} agents can already help
in many chip design tasks, though in many others they remain weak.
Deploying them today lets a company log the design data and agent
trajectories, especially on the tasks handled poorly, and distill the
human designer knowledge into skills that make the next agent attempt
better. Since each ASIC product line carries its own insights and
knowledge, the skills distilled from it are product-specific, and this
growing in-house library becomes a moat that others cannot reproduce.
An emerging business mode is to sell the design-phase data of human
designers, together with such assets, to AI training companies, which
would likely pay a large price for them. For a frontier hardware company this is probably
unreasonable, since it hands over the moat itself; for a mid-scale
company not competing at the frontier, however, it is a valid business
model with a large potential upside.

\item \textbf{To frontier AI labs training LLMs:} RTL and Verilog data alone
are not chip design data; the missing mass is physical design, and
complete, staged or end-to-end design data built on open-source tools
and PDKs is achievable today. The author expects that exhausting all
open-source data will still bring a tangible improvement in chip
design capability, and that this stage takes perhaps 3 months to 1 year.
The next question is then where to obtain proprietary data, and one
potential opportunity is to buy it from a mid-scale hardware company.
This is tricky in two ways. First, as noted above, a model trained on
proprietary tools or PDKs potentially cannot be released publicly.
Second, several frontier AI labs want to design chips themselves for
their own inference (for example, OpenAI's Jalape\~no chip
\citep{openai2026jalapeno}), so the same hardware
company can be a data seller and a competitor at once. Managing the
relationships among these parties can be very tricky, and careful
decisions should be made. The recently announced GPT-Synopsys partnership \citep{synopsys2026gptsynopsys} is an encouraging signal for the community. In any case, improving chip-design capabilities, whether through RL post-training or other forms of training, is essential for frontier AI labs because it closes a critical part of the recursive self-improvement loop.

\item \textbf{To AI-native chip design/EDA startups:} the author
sees four reasonable business modes at this moment. The first is to
build the agent harness specifically for chip design: going beyond a
general coding agent such as Codex or Claude Code by incorporating
gathered or acquired chip design skills, together with internally
built EDA tools that are cheaper and faster, possibly at lower fidelity,
for the agent's repeated tool calls during design. The second is to
post-train open-source LLMs in collaboration with a hardware company
on their proprietary data and deploy them on-site: a hardware company
is more willing to collaborate with a startup than with a frontier AI
lab, because the frontier labs may build chips of their own, while a
startup that does not build its own chip poses no such competitive
concern. The third is to operate as a hardware IP company that simply
delivers the hardware, while internally designing it faster with
agents. The fourth is to sell data to frontier labs for training purposes. In summary, the author believes the key for such startups is
to use their small scale advantage to foster trust with hardware
companies and foundries within a short-term window, and this trust is
the key to their success.
\end{itemize}

%% file: text/07_conclusion.tex
\section{Conclusion}
\label{sec:conclusion}

We measure whether present-day coding agents can improve the EDA
toolchain itself, not merely drive it, and organize the measurement
as three campaigns of increasing scope. The agent rebuilds nine CPU-based EDA
tools from scratch in Rust, matching the quality of mature open-source
references on six of them at 2 to 13$\times$ their speed and on a seventh
in quality but not yet in speed; it optimizes three GPU-accelerated tools
given their source, with the best chains achieving 1.3 to 2$\times$ speedups;
and it rebuilds a complete
RTL-to-GDSII flow that, deployed for end-to-end design by an agent,
reaches sign-off parity with the OpenROAD reference on its Tier-1 suite of
small blocks containing $<$2K standard cells,
trails it on medium designs where placement and routing quality of results
binds, and, like the reference, leaves the largest SoCs short of sign-off.
Along the way we develop a harness with safeguards against reward hacking,
and an evaluation discipline that audits, repairs, and version-pins the
grading instruments with the same rigor as the system under test; we
believe both transfer to any long software-optimization campaign.

The results support two conclusions. First, rebuilding open-source-grade
EDA tools, and a working flow assembled from them, is mostly within reach
of present agents: the failures are concentrated in a small and
well-characterized set of physical design problems rather than spread
across the flow. Second, the agents' speedups come from implementation
rather than algorithmic insight, and the tools where no implementation
slack exists, the optimization engines at the heart of placement and
routing, are exactly the ones the agent fails to reproduce. Proprietary
tools embody decades of such heuristics tuned to the latest technology
nodes, and nothing in our results suggests that an agent could reproduce
them today.